\documentclass[fleqn,usenatbib]{mnras}

\usepackage[T1]{fontenc}

\DeclareRobustCommand{\VAN}[3]{#2}
\let\VANthebibliography\thebibliography
\def\thebibliography{\DeclareRobustCommand{\VAN}[3]{##3}\VANthebibliography}

\usepackage{graphicx}	
\usepackage{amsmath}	
\usepackage{amssymb}	
\usepackage{booktabs}   
\usepackage{multirow}   
\usepackage{listings}   
\usepackage[dvipsnames]{xcolor} 
\usepackage[export]{adjustbox} 
\usepackage{xspace} 
\usepackage{makecell}   
\usepackage{siunitx}    
\usepackage{bm}         
\usepackage{orcidlink}  
\usepackage{listings}

\newcommand{\gmag}{\mbox{$G$}\xspace}
\newcommand{\gmagabs}{\mbox{$M_G$}\xspace}
\newcommand{\gmagRVS}{\mbox{$G_\text{RVS}$}\xspace}

\newcommand{\gcolorabs}{\mbox{$(G_\text{BP}-G_\text{RP})_{0}$}\xspace}

\newcommand{\feh}{\text{[Fe/H]}\xspace}

\newcommand{\Teff}{\mbox{$T_\text{eff}$}\xspace}

\newcommand{\omegai}{\mbox{$\omega_\mathrm{i}$}\xspace}

\newcommand{\logtyr}{\mbox{$\log t[\mathrm{yr}]$}\xspace}

\newcommand{\kms}{\mbox{$\mathrm{km\,s}^{-1}$}\xspace}

\newcommand{\zmax}{z_\text{max}}
\newcommand{\zmin}{z_\text{min}}

\newcommand{\gaia}{\textit{Gaia}\xspace}
\newcommand{\vbroad}{\texttt{vbroad}\xspace}
\newcommand{\vbroaderror}{\texttt{vbroad\_error}\xspace}
\newcommand{\vturb}{\texttt{$V_\mathrm{turb}$}\xspace}
\newcommand{\vsini}{\mbox{$V\!\sin i$}\xspace}
\newcommand{\vtaneq}{\mbox{$V_\mathrm{tan,eq}$}\xspace}

\newcommand{\Msun}{\mbox{$\mathrm{M}_{\odot}$}\xspace}

\DeclareSIUnit{\parsec}{pc}
\DeclareSIUnit{\mas}{mas}

\usepackage{newtxtext,newtxmath} 

\title[Dissecting the \gaia HR diagram III]{Dissecting the \gaia HR diagram  III. 
The distribution of initial stellar rotational velocities in the Solar Neighbourhood}

\author[Girardi et al.]{
L\'eo Girardi$^{1}$\thanks{E-mail: leo.girardi@inaf.it} \orcidlink{0000-0002-6301-3269},
Alessandro Mazzi$^{2}$\thanks{E-mail:  alessandro.mazzi@hotmail.com} \orcidlink{0000-0002-7503-5078},
Guglielmo Costa$^{2,1}$ \orcidlink{0000-0002-6213-6988},
\newauthor
Alessandro Bressan$^{3,1}$ \orcidlink{0000-0002-7922-8440},
Yang Chen$^{4}$,
Chi Thanh Nguyen$^{5,6}$ \orcidlink{0009-0001-4619-7369},
\newauthor
Giada Pastorelli$^{1}$ \orcidlink{0000-0002-9300-7409},
Michele Trabucchi$^{2}$ \orcidlink{0000-0002-1429-2388},
Guglielmo Volpato$^{7}$ \orcidlink{0000-0002-8691-4940},
\newauthor
Simone Zaggia$^{1}$ \orcidlink{0000-0001-6081-379X}
\\
$^{1}$Osservatorio Astronomico di Padova -- INAF, Vicolo dell'Osservatorio 5, I-35122 Padova, Italy \\
$^{2}$Dipartimento di Fisica e Astronomia Galileo Galilei, Universit\`a di Padova, Vicolo dell'Osservatorio 3, I-35122 Padova, Italy \\
$^{3}$SISSA, via Bonomea 365, I-34136 Trieste, Italy \\
$^{4}$School of Physics, Anhui University, 230601, Hefei, China\\
$^{5}$University of Trieste, Piazzale Europa, 1, Trieste, Italy \\
$^{6}$INAF Osservatorio Astronomico di Trieste, Via Giambattista Tiepolo, 11, Trieste, Italy \\
$^{7}$Institut d'Astronomie et d'Astrophysique, Universit\'e Libre de Bruxelles (ULB), CP 226, 1050 Brussels, Belgium 
}
\date{Submitted to MNRAS}

\pubyear{2023}

\begin{document}
\label{firstpage}
\pagerange{\pageref{firstpage}--\pageref{lastpage}}
\maketitle

\begin{abstract}
\gaia Data Release 3 recently provided measurements of line broadening, \vbroad, for more than 3.5 million nearby stars, which were soon shown to be indicative of their spectroscopic projected rotational velocities, \vsini. In this work, we simultaneously fit the colour -- absolute magnitude diagram from \gaia and its observed distribution of \vbroad, for samples in the Solar vicinity covering several vertical slices at different heights from the Galactic Plane. The fitted models are based on the rotating star models from the PARSEC v2.0 suite. The method produces the best-fit distribution of initial rotational velocities, together with the star formation history of each vertical slice. Despite the many approximations involved and the limitations of the present \vbroad data, our models indicate that the field population is largely dominated by slowly-rotating stars, with initial rotational velocities smaller than 0.3 times their break-up velocities. This finding, together with results from the recent literature, suggests that rapidly-rotating stars are less frequent in the general field of the Galaxy than in its star clusters. If this result is confirmed, it should prompt a re-discussion of present methods to calibrate the stellar models, which have so far indistinctly compared the same models to field stars and star clusters.
\end{abstract}


\section{Introduction}
\label{sec:intro}

The ESA \gaia mission has been revolutionary in many ways, helping us to better determine the physical properties of millions of individual stars, and to verify their distribution in space, kinematics, and ages \citep[see, e.g.,][]{deason24,hunt25,perryman26}. One of the (still) less explored measurements of \gaia are the mean broadenings of spectral lines, \vbroad, derived from the spectra taken at a resolution $R=11500$ with the onboard Radial Velocity Spectrometer \citep[RVS;][]{cropper18,sartoretti18}. The \vbroad measurements in the \gaia Data Release 3 \citep[DR3;][]{gaiaDR3} are accurate to about 15 \kms, for stars with \Teff between 3\,500 and 14\,500~K \citep{fremat23}. The physical interpretation of \vbroad is not straightforward: it is derived assuming that the line broadening is only due to rotation, just as in the spectroscopic determinations of the projected rotational velocity, \vsini, where the $V$ is the rotational velocity at the equator and $i$ is the inclination of the rotation axis with respect to the star-observer line. In reality, \vbroad also includes contributions from the atmospheric macroturbulence (\vturb) and from other possible effects like the orbital velocities in binaries, and atmospheric inhomogeneities. However, \citet[][see their figure 11]{fremat23} demonstrate that when \vbroad is larger than a few tens of \kms, it is manly due to rotation, and a good proxy of the \vsini values determined by a few high-resolution spectroscopic surveys like LAMOST, GALAH, APOGEE and RAVE \citep[][respectively]{lamost,apogee_dr16,galah_dr3,rave}, and by the previous compilation by \citet{glebocki05}. \citet{cordoni24} corroborate these claims, and even provide convincing evidence (in their appendix~A) that \vbroad gives a more reliable measurement of \vsini than the Data Release 3 of the survey GALAH \citep{galah_dr3}, in the case of fast-rotators with $\Teff>8000$~K.

The presence of such \vsini data for over 3.5 million nearby stars opens very interesting possibilities. The first one is that we can revise previous determinations of the rotational velocity distribution across the colour--absolute magnitude diagram (CAMD), which were based on much fewer stars observed through lengthy spectroscopic surveys \citep[see][]{royer07}. This aspect has already been illustrated in \citet{fremat23}. What is even more important is that, with the help of evolutionary models, we might assess the distribution of initial rotational velocities in the Galaxy field, gaining further insight on the processes of star formation and evolution. The second interesting possibility is the description of such velocities in open clusters, as first approached by \citet[][see also \citealt{rao26} and \citealt{pancino26}]{cordoni24}, which generally indicates the presence of a significant fraction of fast rotators in their main sequences. Indeed, fast rotators are now considered the main cause of the broad main sequence turn-offs observed in many open clusters in the Galactic Disc \citep{brandt15b}, and in those of the very massive Magellanic Cloud ones \citep[e.g.,][]{ettorre24,kamann25}. As stressed in \citet{brandt15,brandt15c}, the presence of high fractions of fast rotators implies that the ages of young clusters, usually derived from non-rotating stellar evolution models, could be systematically underestimated by about $20$ per cent. High fractions of fast rotators could also affect the interpretation of many different kinds of data, going from spectroscopic abundances of CNO elements to the estimates of the average mass loss prior to the red giant phases. Indeed, as discussed in, e.g., \citet[][]{maeder00,brott11a,brott11b,nguyen22,nguyen25}, stellar models with fast rotation predict an evolution of these quantities (as well as dependencies on initial mass and metallicity) that is very different from the one derived from non-rotating models.

These \vsini data can be complemented with other measurements sensitive to the rotational velocities of stars at different points along the CAMD, as for instance the asteroseismic inferences recently brought up by \citet{aerts25} for main sequence intermediate-mass stars of spectral types B, A and F. They have the advantage of being insensitive to the projection factor $\sin i$ and to uncertainties in the spectral modeling used for \vsini measurements. However, they require the identification of dipole gravity modes, which causes difficult-to-estimate selection effects in the present samples, which are limited to less than 3000 stars.

In this work, we go a step further in the exploitation of \vbroad from \gaia in terms of stellar rotational velocities. Inspired by the observation that most A-type stars in the Solar Neighbourhood are fast rotators \citep{royer07}, we abandon the classical fitting of the CAMD using non-rotating models \citep{daltio21,mazzi24}, and attempt to fit the CAMD together with its rotation data using our new sets of PARSEC v2.0 rotating models \citep{costa19a,nguyen22,nguyen25}. The main goal is to derive, simultaneously, the best-fit distribution of initial rotational velocities and the star formation history (SFH) in the Solar Neighbourhood. Since the SFH have a very evident vertical stratification \citep{mazzi24}, this attempt will also follow the simultaneous fitting of the SFH across a wide range of heights above and below the Galactic Plane. As ambitious as this approach may seem, the work below demonstrates that it is feasible, and well worth of the effort.

In Sect.~\ref{sec:data}, we describe the \gaia data selected for this work, and its characterization in terms of errors and incompleteness in all quantities (photometric, astrometric and spectroscopic). Sect.~\ref{sec:models} describes the creation of ``partial models'' (PM) suitable to describe such data in terms of their distribution in the CAMD and in \vsini. Sect.~\ref{sec:methods} then describes the fitting method. Sect.~\ref{sec:results} presents the final results regarding both the SFH and the distributions of initial rotational velocities. Sect.~\ref{sec:conclusions} discusses their implications, and future improvements.

\section{Building and characterizing the data sample}
\label{sec:data}

The present work adopts essentially the same sample selected by \citet{mazzi24} from \gaia DR3, but now adding the \vbroad information. The main advantage of this choice is that we can take advantage of the already-detailed determinations of the incompleteness and errors in the astrometry-photometry data, as derived in \citet{mazzi24}. But the addition of \vbroad to the analysis brings some additional steps and complications to be described in detail below.

\subsection{The photometric + astrometric data}
\label{sec:photoastrom}

\begin{figure*}
    \centering $0<z[\mathrm{pc}]<52.63$\\
    \includegraphics[width=0.6\columnwidth]{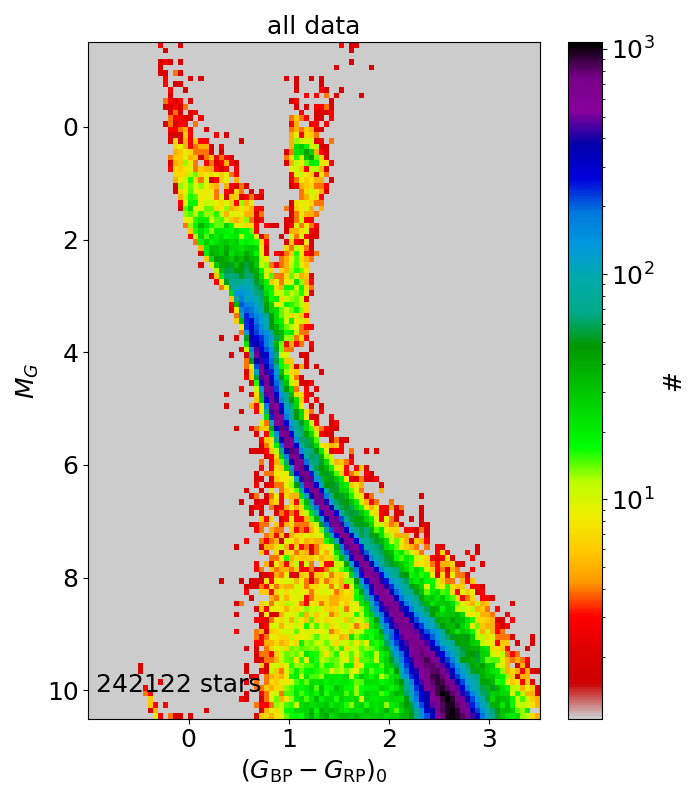}
    \includegraphics[width=0.6\columnwidth]{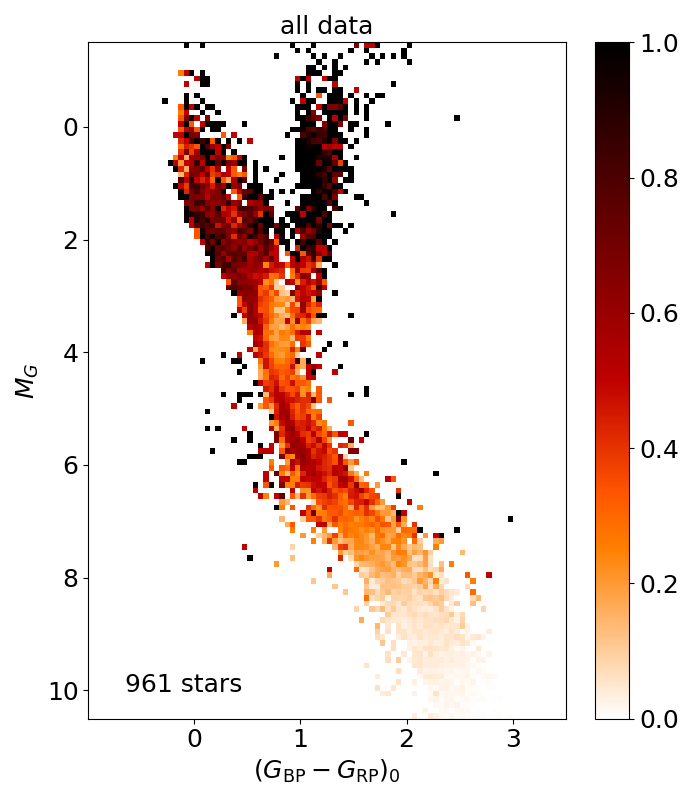} \\
    \centering $368.42<z[\mathrm{pc}]<473.68$\\
    \includegraphics[width=0.6\columnwidth]{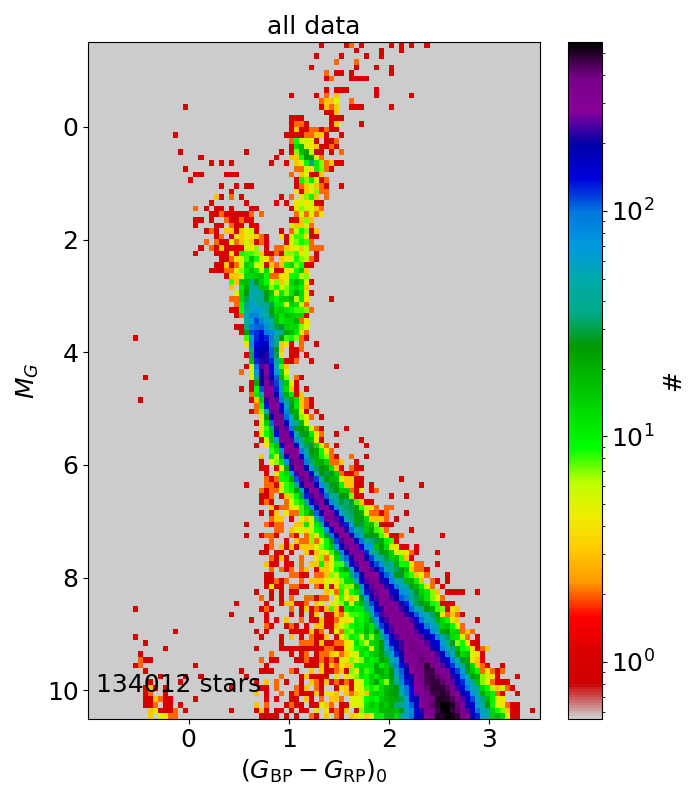}
    \includegraphics[width=0.6\columnwidth]{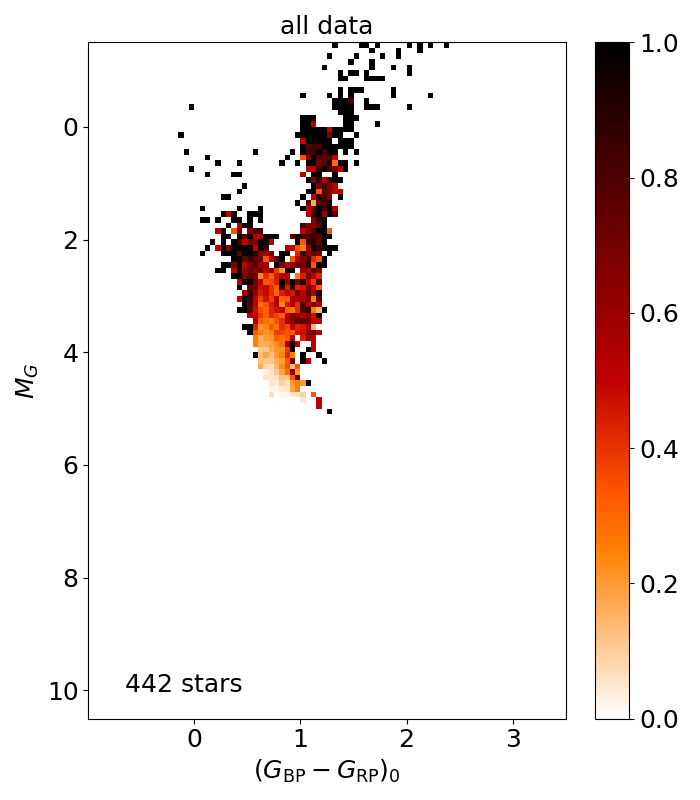}
    \caption{
    Hess diagram for the total number of stars in photometric+astrometric catalogue (left panels), and the completeness of their \vbroad data (right panels), for the $0<z[\text{pc}]<52.83$ (top panels) and $368.42<z[\text{pc}]<473.68$ (bottom panels) slices. The axes refer to the absolute magnitudes and colours in \gaia DR3, namely \gmagabs and \gcolorabs. In all cases, the colour scale refers to $0.05\times0.1$~mag$^2$ bins in the CAMD. To be noticed is the relatively high completeness at the upper part of the CAMD, which fortunately is also the one which better samples the SFH of the Milky Way, for both slices. The slice closer to the Galactic Plane, however, presents a much larger number of stars, especially in the upper part of the main sequence.
    }
    \label{fig:varcomplhess}
\end{figure*}

The sample is contained in a cylinder of radius 200~pc, height 2600 pc, centred on the Galactic Plane ($z=0$) located 17.7~pc below the Sun. This sample is drawn from an initial \gaia DR3 query for all stars with a parallax-derived distance within 1500~pc from the Sun, and avoiding the minor fraction of stars with inconsistent photometry (according to their tabulated \texttt{phot\_bp\_rp\_excess\_factor}, see section 9 of \citealt{riello2021}). We use exactly the same query as \citet[][see their appendix A]{mazzi24}, just with the adition of the parameters \vbroad, \vbroaderror, \texttt{grvs\_mag} and \texttt{grvs\_mag\_error} among the retrieved quantities. In total, the sample contains 5\,128\,792 stars and is then ``sliced'' into 28 sub-sections covering different heights, $z$, above and below the Galactic Plane. The photometry is corrected by the extinction indicated by the 3D maps of \citet{vergely2022}, together with the extinction coefficients derived as in \citet{girardi08} from an \citet{odonnell} $R_V=3.1$ extinction curve. At this point, we can build the CAMD involving the absolute magnitude \gmagabs and colour \gcolorabs, as shown in the left panels of Fig.~\ref{fig:varcomplhess} for the slices limited by $0<z\textrm{[pc]}<52.83$ and $368.42<z\textrm{[pc]}<473.68$.

For each slice in $z$, the photometric and astrometric errors as a function of CAMD position are simulated by means of artificial star tests (AST), that is, simulated fake stars uniformly distributed across the cylinder subsection. In order to do this, every fake star is assigned a random colour-absolute magnitude inside the intervals considered in this work. We use the median errors as a function of apparent $G$ magnitude, provided in the \gaia DR3 catalogue and collected separately for each vertical slice, to artificially scatter the fake stars in colour, apparent magnitude, and parallax.  Finally we use GaiaUnlimited \citep{cantat23} routines to assign the fake star a probability of being observed in \gaia DR3, given its apparent magnitude and coordinates. The procedure finishes to produce a catalogue with $\sim\!1.2$ million fake stars per vertical slice covering the entire range of stellar parameters, and with realistic completeness and photometric-astrometric errors. From it, we derive the distributions of incompleteness and photometric errors as a function of position in the CAMD \citep[see also][]{mazzi24}. 

\subsection{Adding the \vbroad data}

\begin{figure*}
    \centering $0<z[\mathrm{pc}]<52.63$\\
    \includegraphics[width=\textwidth]{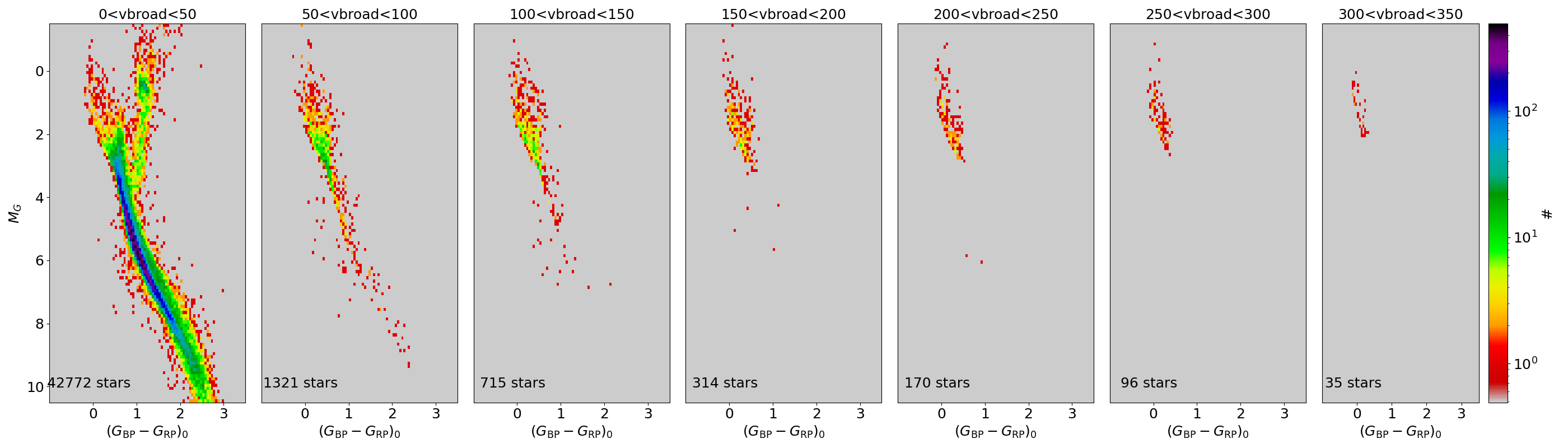}    
    \centering $368.42<z[\mathrm{pc}]<473.68$\\
    \includegraphics[width=\textwidth]{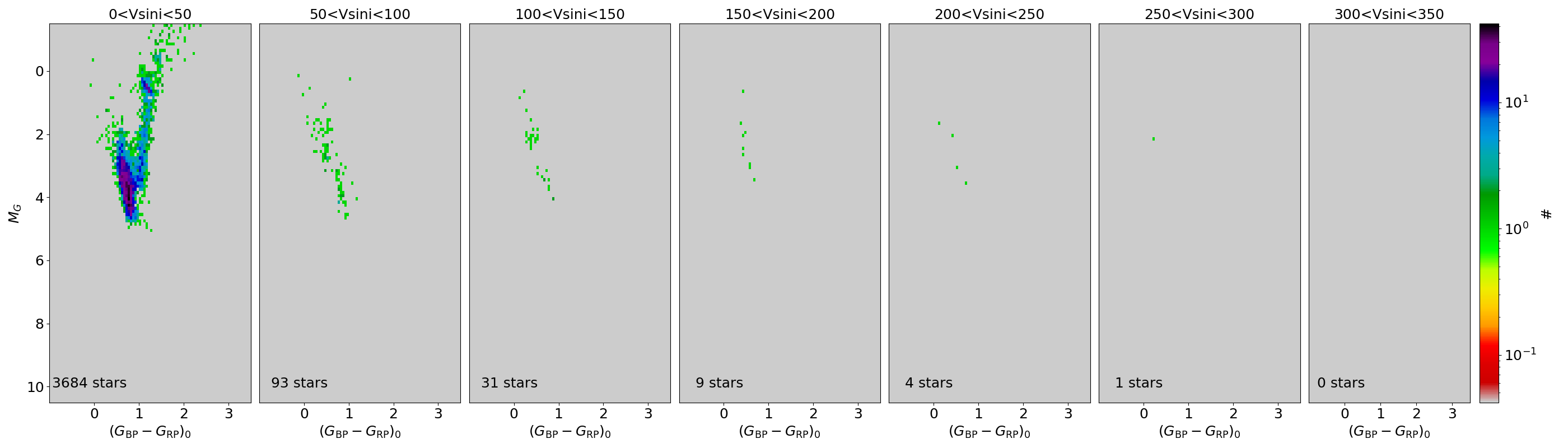}
    \caption{
    Example of sliced Hess diagrams for two of our cylinder sections ($0<z[\text{pc}]<52.83$ in the top panels, $368.42<z[\text{pc}]<473.68$ in the bottom panels). They are essentially the same data as in Fig.~\ref{fig:varcomplhess}, but split into seven intervals of \vbroad (or, equivalently, \vsini). The numbers in the panels indicate the total number of stars at each \vbroad interval. We note that high-\vbroad stars become scarce in the vertical slices far from the Galactic Plane, and stars with $\vbroad>350$~\kms are extremely rare. }
    \label{fig:obshess}
\end{figure*}

We then consider the quantity \vbroad, also downloaded from \gaia DR3. All stars with a valid \vbroad measurement are used to build a ``velocity-sliced CAMD'' (hereafter VCAMD), which is illustrated in Fig.~\ref{fig:obshess}. They are essentially a set of 7 CAMDs containing stars in different intervals of \vbroad, going from the minimum value of 0 to a maximum of 350~\kms at intervals of 50 \kms. Despite \citet{fremat23} having explored \vbroad  values up to 600~\kms, the number of stars with \vbroad larger than 350~\kms is simply negligible, and they are generally confined at low $|z|$, as expected from their likely identification with massive stars. 

Since only a fraction of \gaia DR3 stars have valid \vbroad measurements, the incompleteness of the data should be taken into account. We do it in a completely empirical way: we simply divide the total number of stars with \vbroad measurements, by the total number of stars with photometric+astrometric measurements, as a function of CAMD position, for each vertical slice. The resulting ``\vbroad completeness map'' is illustrated in the right panels of Fig.~\ref{fig:varcomplhess}.

At this point, we have the VCAMD representing the distribution of measured \vbroad values, and its completeness with respect to the photometric-astrometric catalogue. The completeness of the photometric-astrometric data itself has already been estimated with the AST procedure described above (Sect.~\ref{sec:photoastrom}), and in \citet{mazzi24}. A simple multiplication of these two completeness maps produces a total completeness map, which indicates the fraction of the total sample of Milky Way stars which is effectively represented in the VCAMD from \gaia DR3. This simple method is equivalent to the GaiaUnlimited ``subsample method'' described by \citet{castroginard23}.

\begin{figure}
    \centering
    \includegraphics[trim=30 0 40 20,clip,width=\columnwidth]{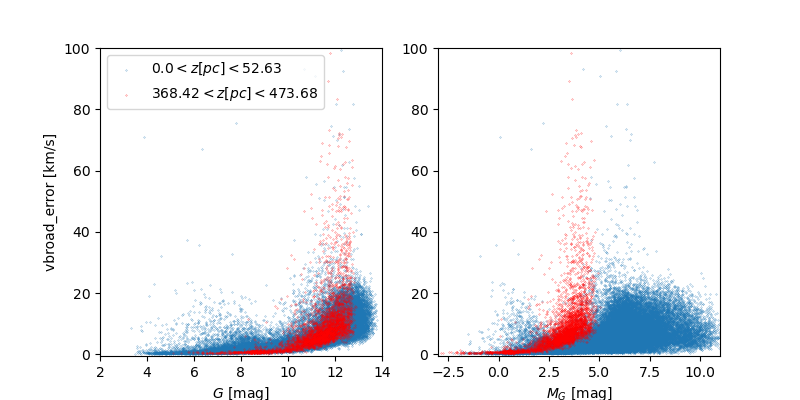}
    \caption{
    Errors in \vbroad, against the apparent (left panel) and absolute magnitudes (right panel), for two vertical slices of \gaia data, as in the legend.
    }
    \label{fig:vbroaderrors}
\end{figure}
Note that in setting this procedure, we make a few assumptions: 
\begin{itemize}
    \item We assume that the completeness of the \vbroad data is independent of the \vbroad values themselves. This is likely true for the interval of measured $\vbroad>5$~\kms, which is the only one included in the \gaia DR3 catalogue. The effect of this 5~\kms cut will be discussed later in this work. 
    \item The tabulated errors in \vbroad measurements (namely \vbroaderror in \gaia DR3) are not used in the constrution of the VCAMDs.
\end{itemize}
The latter approximation is justified in two ways: 
\begin{enumerate}
    \item At the limit of small values, \vbroad is dominated by the atmospheric turbulent velocity (or macroturbulence, \vturb), which is a complicated function of spectral type, but generally limited to values smaller than 15~\kms.
    \item For the bulk of our samples, the \vbroaderror values are confined to less than 20~\kms, as illustrated in Fig.~\ref{fig:vbroaderrors}. Such errors become comparable to our 50~\kms separation in \vsini only at faint apparent magnitudes ($\gmag\gtrsim11$~mag), and even so, it is only for a minority of the observed stars. In terms of absolute magnitudes, this could become a problem only for vertical slices with $|z|>400$~pc, for which the stars with large \vbroaderror start appearing at absolute magnitudes comparable to the oldest main sequence turn-off at $\gmagabs\approx4$~mag. For reasons to be stated later, such vertical slices (and also such faint stars) will not be considered in our final results.
\end{enumerate}

To these considerations, we should add a third one: depending on the adopted literature, the relationship between \vbroad and \vsini may appear somewhat more uncertain than has been assumed so far, especially for faint targets. The Monte Carlo simulations from \citet{fremat23} indicate errors confined to within 20\% for targets brighter than $\gmagRVS=9$~mag, but much larger errors at the fainter end, reaching as much as 60\%. This latter figure would imply errors significantly larger than our 50~\kms separation for many stars with large \vbroad. However, a dramatically different indication comes from the comparison between \vbroad and \vsini determinations from large spectroscopic surveys: \citet[][in their appendix B]{cordoni24} finds a good agreement between \vbroad and \vsini values determined by GALAH DR3 \citep{galah_dr3}, and also with values in the compilation from \citet{glebocki05} -- with the exception of stars with $\Teff>8000$~K for which the GALAH values might be in error. \citet{fremat23} instead finds a much more confusing situation with different spectroscopic surveys often providing discrepant \vsini\ measurements. However, the major uncertainties found by \citet{fremat23} occur at the limit of small line broadening (say less that 100~\kms, see their figure 11) where the scatter in the empirical \vsini vs.\ \vbroad relations reaches a few tens of \kms for some surveys such as RAVE and LAMOST. What comes out from these comparisons, overall, is that \vbroad seems to be a reliable proxy for the mean spectroscopic \vsini -- except for the slowly-rotating stars for which \vbroad is dominated by \vturb.

This latter aspect somewhat complicates, but does not invalidate, the interpretation of such data in terms of \vsini. 
Overall, we are doing a first attempt to model the \vbroad data while avoiding the many implicit (and difficult to model) complications in the conversion from measured line broadening to \vsini. If our approach is promising enough (as the reader will judge later in this paper), future works will have to face these complications, with a full characterization of the relation between the \gaia \vbroad and \vsini -- or, even better, with a consistent recalculation of \vbroad from the synthetic spectra of rotating star models.

\section{Models}
\label{sec:models}

As in our previous papers, partial models (PM) are defined as the Hess diagrams of complete stellar populations spanning limited intervals of age and metallicities, as they would be observed (or sampled) by the experiment under consideration. Compared to the PMs built by \citet{mazzi24}, the only novelty in this work is the inclusion of the present-day values of the projected rotational velocities (\vbroad or \vsini), which have to be considered in all steps of the model production, as will be detailed below. 

\subsection{Adopted stellar evolutionary models}
\label{sec:stev}

Our PMs are built from the PARSEC v2.0 suite of stellar evolution models  \citep{costa19a,costa19b,nguyen22,nguyen25}, which are freely available in the format of evolutionary tracks (in \url{https://stev.oapd.inaf.it/PARSEC}) and isochrones (in \url{https://stev.oapd.inaf.it/cmd}). They cover a wide range in initial mass (from the non-rotating stars of mass 0.1 \Msun, passing through the onset of long-lasting rotation at masses $\sim1.2$~\Msun, up to a maximum of 14 \Msun), metallicity (13 values between $Z=0.0001$ and 0.03), and \omegai (7 values from 0 to 0.99). We recall that \omegai is the initial value of the parameter $\omega$, at the zero-age main sequence. $\omega$ is simply the rotational angular velocity with respect to the critical break-up velocity above which the equatorial layers get detached from the rotating star:
\begin{equation}
    \omega = \frac{\Omega}{\Omega_\mathrm{c}}, \,\,\, \Omega_\mathrm{c}=\left(\frac{2}{3}\right)^{3/2}\sqrt{\frac{GM}{R_\mathrm{pol}^3}},
\end{equation}
where $G$ is the gravitational constant, $M$ is the stellar mass, and $R_\mathrm{pol}$ is the polar radius. $\omega$ encodes the instantaneous effects of rotation in the star, but it changes during stellar evolution due to the expansion/contraction of the star and its internal redistribution of angular momentum. \omegai instead specifies a family of evolutionary models, which can be put together and interpolated to generate isochrones.

Interpolations inside this grid of evolutionary tracks are made with the latest version of the code TRILEGAL \citep[see][]{girardi05,nguyen25}, which is also used to generate the PARSEC v2.0 isochrones provided online\footnote{https://stev.oapd.inaf.it/cmd}. Bolometric correction tables computed as in \citet{girardi19} and \citet{chen19} are used to provide the stellar absolute magnitudes as a function of their surface properties and of their inclination on the sky.

\subsection{Creating partial models for single stars}
\label{sec:pmsin}

Classical Hess diagrams are matrix representations, in colour-magnitude space, of the stellar density. In this work, we introduce a third dimension in this matrix representation, so as to define "sliced Hess diagrams". This third dimension will be used to store information on the additional observable we have: the present-day value of \vsini. More precisely, we will create PMs in the intrinsic color--absolute magnitude--\vsini\ space, and will refer to these diagrams as velocity-sliced CAMDs (VCAMDs for short). 

Classical PMs are just a function of age and metallicity. In our case, a third dimension should be added to deal with rotation. A natural candidate is \omegai, which, together with the evolving stellar equatorial radius, ultimately determines the distribution of \vsini in the PMs.

Two kinds of PMs can be distinguished:
\begin{enumerate}
    \item The original PMs represent complete populations, with the stellar numbers suitably rescaled by a constant that ensures a certain total quantity of stellar populations. In our case, we choose the normalized PMs that represent a total mass of stars initially-formed of 1 \Msun. In this way, we will later be able to easily convert the derived quantity of such PMs into star formation rates.  
    \item Such original PMs are then degraded so as to include the known errors in all the measurements, and so as to exclude the fraction of stars that are not present in the observed samples. This implies corrections in the photometry and in the \vsini\ values, and, mainly, the application of the known incompleteness to the original PMs. All these corrections are, in general, a function of the apparent magnitudes, and hence of the assumed PM mean distances.
\end{enumerate}

In practice, PMs are created by means of huge simulations of stars belonging to a given age--metallicity--\omegai\ interval, with limits $t_1,t_2,\feh_1,\feh_2,\omegai_1,\omegai_2$. The simulations assume a uniform sampling of these intervals. We adopt the same age and metallicity intervals as in \citet[][]{daltio21} and \citet{mazzi24}: The age bins are 0.2~dex wide in $\logtyr$ in the interval that goes from 7.1 to 10.1; to this we add a very young age bin going from $\logtyr=6.6$ to 7.1. There are five metallicity bins per each age bin; they are 0.12~dex wide and are distributed around a reference age-metallicity relation (AMR) given by $\feh=\alpha(t-4.5\mathrm{Gyr})$, with $\alpha=-0.4\mathrm{dex}/12\mathrm{Gyr}$, which is designed to reproduce the bulk of stars in the APOGEE \citep{apogee,apogee_dr17} spectroscopic survey \citep[see figure 4 in][]{daltio21}. Last but not least, we adopt the same intervals in \omegai\ as in \citet{ettorre24}, that is: \omegai bins are 0.1 wide, and separated by $\Delta\omegai=0.1$. The only (small) exception to this rule is the bin with the highest \omegai, which is limited by $0.9\le\omegai<0.99$. 

Simulations are performed with the TRILEGAL code in its latest version. The code performs all necessary interpolations inside the grids of stellar evolutionary tracks and bolometric corrections, for all quantities of interest, generating isochrones and populating them on the fly, either with the desired quantity of stars or according to a pre-defined star formation rate. An initial mass funtion (IMF) is also assumed. The stellar properties are stored into matrices that are later converted into the final PMs. As for the resolution of the PMs in the VCAMDs, we initially assume the same intrinsic colour--absolute magnitude resolution as in \citet{daltio21} and \citet{mazzi24}, that is, $\Delta\gmagabs=0.1$~mag resolution in magnitude and $\Delta\gcolorabs=0.05$~mag resolution in colour. We will hereafter refer to this as our "resolution 1X", which is adopted for all the basic calculations that lead to the production of PMs. For the \vsini, we adopt a resolution of $\Delta\vsini=50$~\kms, which is a few times larger than the typical errors mentioned in \vbroad\ from Gaia DR3 \citep{fremat23}, at any \Teff.

With these definitions, we are ready to start the creation of PMs. For every PM, at least $5\times10^6$ single stars are simulated along the corresponding isochrones, which are evenly distributed in age, metallicity and \omegai inside every interval. A \citet{kroupa02} IMF is assumed to populate the isochrones. 

The simulated stars are then located inside the VCAMDs. Each star is assigned a random inclination $i$ taken from an isotropic distribution -- therefore the probability of a given $i$ is proportional to $\sin i$. The intrinsic stellar colours and absolute magnitudes, which are inclination-dependent \citep[see][]{girardi19}, are then selected from the isochrones. The projected rotational velocity is computed from the approximation 
\begin{equation}
    \vsini=\vtaneq\sin i, 
\end{equation}
where \vtaneq\ is the tangential rotational velocity at the equator, in \kms. We notice that this approximation is perfectly valid for spherical stars, but not so much for fast-rotating stars, which have their maximum surface fluxes at the pole rather than at the equator (but see Appendix~\ref{app:vtan}).  The \vtaneq\ values, in turn, are the result from the complex evolution of the stellar equatorial radius and rotational velocity, predicted from the PARSEC v2.0 evolutionary models.

Finally, the total initial mass of this simulation is computed, and used to normalise the PM initial mass to ``1 \Msun per yr of stellar population formed inside the age interval''. 

\begin{figure*}
    \includegraphics[width=\textwidth]{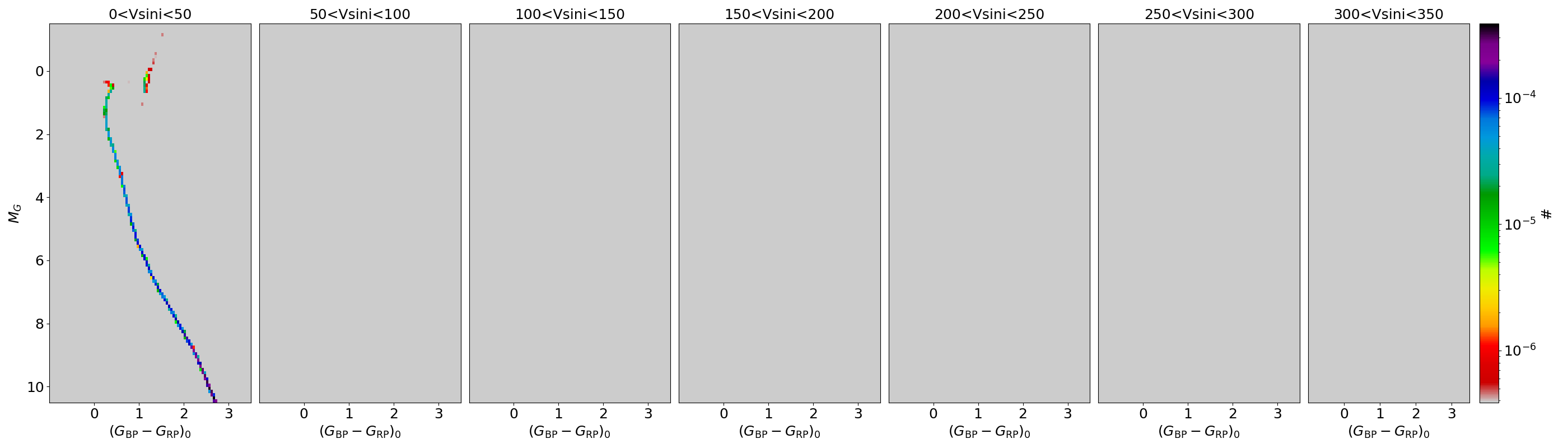}
    \includegraphics[width=\textwidth]{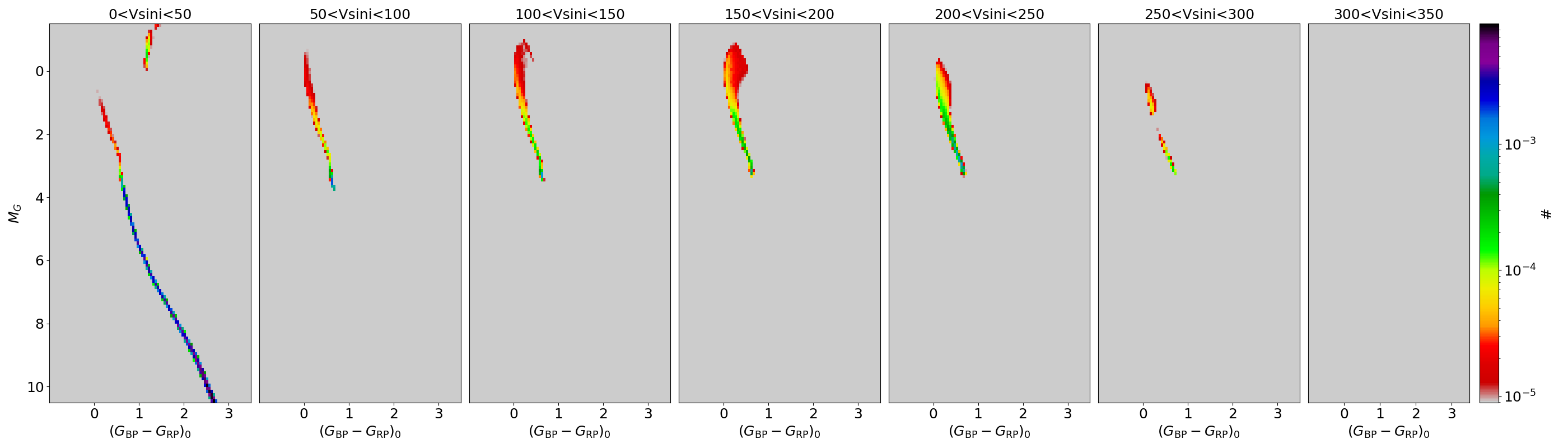}
    \includegraphics[width=\textwidth]{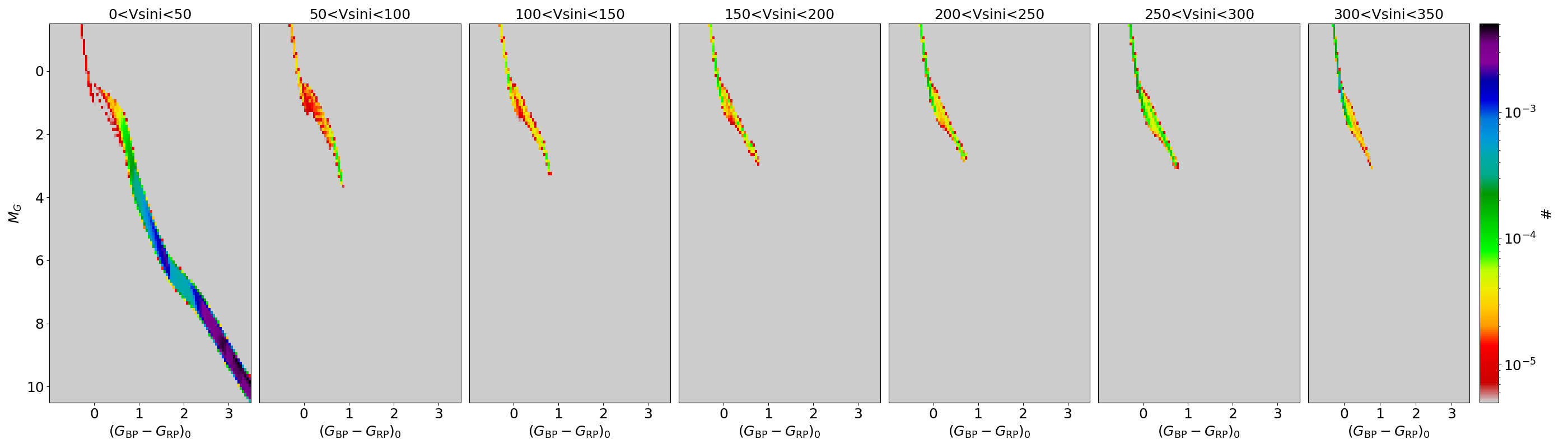}
    \caption{
    Examples of PMs for single stars. Top panels: for near-solar metallicity ($\delta=0$), ages $\log t[\mathrm{yr}]$ between 8.5 and 8.7 and \omegai values comprised between 0 and 0.1; middle panels: the same for \omegai values comprised between 0.9 and 0.99; bottom panels: a very young PM of $\delta=0$, $\log t[\mathrm{yr}]$ ages between 6.6 and 7.1, and \omegai between 0.9 and 0.99. The colour scale indicates the number of stars in each CAMD cell of $\Delta\gmagabs=0.1$~mag per $\Delta\gcolorabs=0.05$~mag. The PMs refer to a star formation rate of 1$\Msun \mathrm{yr}^{-1}$. }
    \label{fig:PMsingle}
\end{figure*}

Some PMs generated in this way are illustrated in Fig.~\ref{fig:PMsingle}. A few obvious properties of these PMs, derived from the inspection of the entire database, are:
\begin{itemize}
    \item PMs with large values of \omegai progressively populate the bins with $\vsini>50$~\kms, by relocating increasing fractions of their main sequences with $M_G<4$~mag towards those bins. 
    \item PMs with modest values of \omegai have their main sequences in the VCAMD almost indistinguishable from those at $\omegai=0$, but for the fact that they start populating bins with $\vsini>50$~\kms. PMs with $\omegai\gtrapprox0.5$, instead, present different colour-magnitude morphologies at the turn-off region too.
    \item PMs with ages $\logtyr>9.9$ do not contain stars with \vsini larger than 50~\kms. This is because rotation is turned-off in low-mass star models with radiative cores in their main sequence \citep[see][]{nguyen22,ettorre24}, supposedly because of magnetic braking due to fields developing in their extended convective envelopes. 
    \item All PMs with ages $\logtyr>8.7$ have helium-burning sequences inside the CAMD area, but they are all confined into the $0\le\vsini[\kms]<50$ bin. This reflects the large reduction in the \vtaneq when stars expand to become red giants \citep[see][]{costa19a,nguyen22}\footnote{For even older ages, this expectancy of low rotation rates at He-burning phases was taken into consideration already during the computation of the lowest-mass He-burning tracks, which were computed for $\omegai=0$ \citep{nguyen22}.}.
\end{itemize}

\subsection{Correcting for measurement errors and incompleteness, and speeding up}
\label{sec:pmcorr}

As anticipated in Section~\ref{sec:data}, completeness and error maps are computed in two steps: first, they are estimated for the astrometric+photometric catalog, exactly as in \citet{mazzi24}. Then we multiply the astrometric+photometric completeness by the completeness of the \vbroad data. This is done for every colour-magnitude bin in the VCAMD.

The final database of PMs involves 16 age bins, 5 metallicity bins, and 10 \omegai bins, totalling 800 PMs for every single slice, every one with a dimension of $(7\times120\times90)$ \vsini-magnitude-colour bins. This makes a huge database, and requires some optimization to be dealt with: 
\begin{itemize}
    \item The primary optimization is that the error map is computed and applied only to VCAMD bins that have a non-null model value. Moreover, since the completeness can be computed only for VCAMD bins which effectively have observed stars, the computation of error maps is skipped for a large section of the VCAMD.
    \item A posteriori, we verified that the colour-magnitude resolution adopted to compute the PMs was too fine: in the end, large sections of the VCAMDs presented negligible numbers of stars, hence causing doubts about their real utility in the fitting, and hampering an easy analysis of the fitting residuals (see Sect.~\ref{sec:results} below). For this reason, the entire database of PMs was rebinned by factors of $4\times4$, that is, the numbers in 16 adjacent colour-magnitude bins were added so that the final resolution was of $\Delta\gmagabs=0.4$~mag and $\Delta\gcolorabs=0.2$~mag. The same rebinning was adopted in the VCAMD of the observations, and resulted in an efficient speeding of the entire fitting process (Sect.~\ref{sec:methods}). We hereafter refer to this case as our ``resolution 4X'', and set it as the default for the model fitting steps. Appendix~\ref{app:CAMDresolution} will analyse the effect of this rebinning in our final results.
\end{itemize}

\subsection{Computing the total model}

At this point, \textit{for every single vertical slice of data $j$} we have a database of 800 partial models covering different ranges of age, metallicity, and \omegai, that we label as $\mathrm{PM}_{ik}^{\delta}$, where $i$ is a label for the age bin, $k$ is a label for the \omegai bin, and the $\delta = [-2,-1,0,+1,+2]$ is a label for the metallicity offset with respect to the a reference AMR.

The total model $\text{M}$ built to represent the data is made from a linear combination of these 800 PMs. Moreover, we assume that the distribution of initial rotational velocities is independent of age and metallicity, and that the models follow a simple AMR. These assumptions translate into:
\begin{equation}
      \text{M} = 
    \sum_{i=1}^{16} a_{i} \left[ \sum_{k=1}^{10} b_k \text{PM}_{ik}(\feh_{i})\right],   
\end{equation}
where $a_i$ are the coefficients of every age bin, and $b_k$ are the coefficients of every \omegai bin. As an additional constraint, we set 
\begin{equation}
     \sum_k b_k =1
\end{equation}
which ensures the final $a_i$ will be in units of ``solar masses formed per year''. The $\text{PM}_{ik}(\feh_{i})$ are the results of linear interpolations between PMs for the same age bins (and fixed \omegai) but at different metallicities, according to the AMR, that is 
\begin{equation}
    \label{eq:pm_metallicity}
    \mathrm{PM}_{ik}(\feh_{i}) = (1-f_{i}) \mathrm{PM}_{ik}^{-} + f_{i} \mathrm{PM}_{ik}^{+}
\end{equation}
where $\mathrm{PM}_{ik}^{-}$ and $\mathrm{PM}_{ik}^{+}$ are the partial models at metallicity $\feh_{i}^{-}$ and $\feh_{i}^{+}$ respectively and at the age $i$ that brackets the target metallicity, and $f_{i}=(\feh_{i}-\feh_{i}^{-})/(\feh_{i}^{+}-\feh_{i}^{-})$. This approximation allows us to compute a limited number of partial models, but still being able to simulate the whole metallicity range of interest.

Differently from \citet{mazzi24}, we do not consider any additional halo model being added in the definition of the total model M. The reason is that, as we will see below, the data useful for this work is limited to regions very close to the Galactic Plane, which are dominated by metal-rich disk populations. 

\subsection{What about the binaries?}

Works dedicated to the fitting of \gaia CAMD and derivations of the local SFH have often adopted very simple prescriptions for binaries, assuming that they amount to a fixed fraction of the single stars and that they follow a flat distribution of mass ratios between a minimum value and 1 \citep[see for instance][]{alzate20,gallart19a,gallart24,ruiz20}. These approaches do not consider the complex distributions of binary periods, eccentricities, and mass ratios that were revealed in so many empirical works in the literature \citep[see][and references therein]{moe17}. Moreover, they do not consider that the observability of the binary components by \gaia depends on the angular separation \citep{ziegler18,brandeker19,castroginard24_ruwe}, and hence varies with distance. Exceptions to these rules are the CAMD-fitting works by \citet{alcazar25}, \citet{daltio21} and \citet{mazzi24}, which adopted distributions of periods, eccentricities and mass ratios based on real observations (namely, based on the \citealt{arenou11}, \citealt{Eggleton2006} and \citealt{moe17} compilations). Our previous papers \citep{daltio21,mazzi24} also considered the different evolutionary paths that these parameters imply for close binaries. Moreover they take into account that a fraction of the wide binaries are effectively observed as single stars by \gaia, depending on their angular separation and brightness contrast; this fraction is of the order of 10\% for stellar samples within $200$~pc \citep{daltio21}, and increases for larger distances. Although they conclude that the final results for the SFH depend little on the prescriptions adopted for binaries, they reveal the intricacy of this argument, and a number of intriguing results -- such as, for instance, different fractions of binaries being derived from different sections of the \gaia CAMD \citep{daltio21}. 

Although we recognize that a suitable modelling of the binaries is important, we believe that we are still far from this, even in the case of the \gaia sample, and especially when we start dealing with rotation. Building models for rotating stars in binaries would involve a whole set of new assumptions about their distribution of initial rotational velocities and orientations, and their evolution, which is simply too complicated for the moment. In other words, \textit{it is still not tempting to consider the rotation in binaries when the rotation in single stars is still so widely ignored, and little-constrained, in the literature}. 

Another difficulty with non-resolved rotating binaries is that they cannot be characterized with a single \vsini but for a few special cases, for instance for equal-mass components (twins), or for binaries with a large brightness contrast, for which the \vsini of the brightest component should prevail. \citet{fremat23} do not mention measurements or simulations of \vbroad for binaries. How their measured \vbroad correlate with the \vsini of the two components, is yet to be explored.

Therefore, we decide to simplify the problem by simply ignoring the presence of close binaries. We assume that the bulk of the stars are either single or in binaries so wide that they appear as single stars and their rotation rates are not affected by the binarity. Moreover, the components of these very wide binaries are assumed to follow the same IMF of single stars, hence making irrelevant any assumption about the distribution of mass ratios, and even the definition of a binary fraction. In doing so, we finish to ignore that a fraction of the wide binaries is effectively observed as single stars by \gaia (as taken into account by \citealt{daltio21} and \citealt{mazzi24}). We hope to revise these assumptions in the near future, especially after \gaia DR4 provides richer information about the properties of multiple systems among nearby stars.

\subsection{Summary of model parameters}

To summarise, the parameters that determine a total model for a vertical slice $n$, $\theta_{n}$, are:
\begin{itemize}
    \item the star formation rate, defined by 16 values of $a_i$, in units of ``initial mass of stellar populations formed per year'';
    \item the initial distribution of rotation rates, defined by the 10 values of $b_k$, in mass fraction;
    \item the deviations from a reference AMR (the same one as in \citealt{mazzi24}) at 3 different ages;
    \item two small offsets in the CAMD diagram, $\delta\gmagabs$ and $\delta\gcolorabs$, which are set to compensate the likely presence of offsets between the synthetic photometry of \gaia performed by us \citep[see][]{chen19}, and the real photometry presented in \citet{gaiaEDR3}\footnote{Such offsets are commonly found in different photometric systems, and usually amount to just a few hundredths of magnitude. They are unavoidable given the differences between telescope+filter throughputs measured in laboratory (and used in the synthetic photometry), and the real ones effective in space.}. However, the reduction of the VCAMD resolution in our default ``resolution 4X'' models makes these offsets irrelevant, so they are both set to null.
\end{itemize}

Similar sets of parameters are defined for all the $N_\mathrm{slice}$ vertical slices of data to be considered. The only parameters considered to vary between different vertical slices are the $a_i$. Rotation rates $b_k$ and mean AMR are assumed to be the same for all vertical slices. So, the total number of parameters that make a model, when we consider all slices, is $16\times N_\mathrm{slice}+(10+3)$. 

\subsection{Computing the likelihood of a total model}

To compare a model for a slice $n$ produced with a specific set of parameters $\theta_{n}$ to the data, we need to choose a likelihood function. As we are dealing with counts, the most immediate choice is a Poisson likelihood which, in its logarithmic form, is the following:
\begin{multline}
    \ln\mathcal{L}(\theta_{n}) = \sum_{j=1}^{N_{\mathrm{VCAMD}}} \Bigl[ -\mathrm{M}_{n,j}(\theta_{n}) + \mathrm{O}_{n,j} \ln\bigl(\mathrm{M}_{n,j}(\theta_{n})\bigr) + \\
    - \ln(\mathrm{O}_{n,j}!) \Bigr]
    \label{eq:likelihood}
\end{multline}
where M and O are the VCAMDs of the model computed with the parameters $\theta_n$ and of the observations, respectively, while $j=1,...,N_{\mathrm{VCAMD}}$ stands for the index of the cells of each VCAMD. The total likelihood is then obtained as the sum of the likelihoods of the single slices:
\begin{equation}
    \ln\mathcal{L}(\theta) = \sum_{n=1}^{N_{\mathrm{slice}}} \ln\mathcal{L}(\theta_{n}) + \ln\mathcal{L}(\bm{\mathit{a}}_{0},\pmb{\Sigma};\bm{\mathit{a}})
\end{equation}

As detailed in \citet{mazzi24}, the method includes an optional ``spatial correlation between $\theta_{n}$ values'', which appears as the additional term $\ln\mathcal{L}(\bm{\mathit{a}}_{0},\pmb{\Sigma};\bm{\mathit{a}})$ in the likelihood. These correlations require an additional computational cost that is not tractable for the present case, considering our limited resources and the large number of $\theta_n$ parameters we are aiming to fit. Therefore, this spatial correlation was not used in the present work, where we adopt $\ln\mathcal{L}(\bm{\mathit{a}}_{0},\pmb{\Sigma};\bm{\mathit{a}})=0$.

\section{Methods}
\label{sec:methods}

\subsection{Selection of the colour-magnitude interval and vertical slices}
\label{sec:camd_selection}

\begin{table*}
    \caption{Properties of the vertical slices considered in this work. 
    }
    \label{tab:counts_zlice1}
    \centering
    \setlength\tabcolsep{3.0pt}
    \begin{tabular}{@{\extracolsep{4pt}}cccccccccccccc@{}}
        \toprule
        &  & & \multicolumn{4}{c}{\# of stars with $\vbroad>0$~\kms and} & \multicolumn{3}{c}{\# of stars with $\vbroad>50$~\kms and} \\
        \cline{4-7} \cline{8-10}
        $\zmin~[\text{pc}]$ & $\zmax~[\text{pc}]$ & used? & $\gmagabs<4.5$ & $\gmagabs<2.0$ & \shortstack{($\gmagabs<2.0$ \& \\ $\gmagRVS<10$)} & $\gmagabs<1.0$  & $\gmagabs<4.5$ & $\gmagabs<2.0$ & $\gmagabs<1.0$  \\
        \cline{1-10}
         $-$473.68 & $-$368.42 & N & 4340 & 779 & 773 & 487 & 161 & 28 & 4 \\ 
         $-$368.42 & $-$263.16 & N & 7593 & 1216 & 1216 & 826 & 299 & 68 & 17 \\
         $-$263.16 & $-$157.89 & Y & 12503 & 1911 & 1911 & 1179 & 671 & 255 & 56 \\
         $-$157.89 & $-$105.26 & Y & 8444 & 1495 & 1495 & 850 & 755 & 328 & 80 \\
         $-$105.26 &  $-$52.63 & Y & 10943 & 2121 & 2121 & 1032 & 1512 & 624 & 124 \\
          $-$52.63 &    0.00 & Y & 12771 & 2582 & 2582 & 1179 & 2444 & 984 & 235 \\
            0.00 &   52.63 & Y & 12164 & 2560 & 2560 & 1163 & 2502 & 1005 & 242 \\
           52.63 &  105.26 & Y & 12194 & 2383 & 2383 & 1115 & 2063 & 818 & 180 \\
          105.26 &  157.89 & Y & 9587 & 1841 & 1841 & 954 & 1171 & 520 & 127 \\
          157.89 &  263.16 & Y & 13893 & 2232 & 2232 & 1365 & 839 & 351 & 73 \\
          263.16 &  368.42 & N & 7557 & 1118 & 1118 & 736 & 358 & 118 & 22 \\
          368.42 &  473.68 & N & 3678 & 678 & 678 & 451 & 135 & 33 & 7 \\
        \bottomrule
    \end{tabular}
\end{table*}

The CAMD region to be explored should, ideally, have a good level of completeness, low astrometric-photometric errors, and a good sensitivity to the main parameters to be explored in this work, namely age and \omegai. These requirements point to a CAMD limited to $\gmagabs<4.5$~mag, which is the approximate brightness of the oldest main sequence turn-off. The bright, blue and red limits are naturally set by the presence of real data in the CAMD (see Fig.~\ref{fig:obshess}), and are set to $-1<\gcolorabs<3.5$, and $\gmagabs>-1.5$~mag. These would be the same intervals adopted in our preferred solutions in \citet{daltio21} and \citet{mazzi24}.

There are, however, two additional reasons to further limit the CAMD area at the faintest magnitudes: 
\begin{enumerate}
    \item The point at the lower main sequence at which the rotation is assumed to be turned-on by the absence of magnetic braking. This limit is very uncertain. In PARSEC v2.0 models, rotation is simply assumed to be gradually ``activated'' across the 0.3~\Msun interval in which convective cores develop in the main-sequence models \citep[between the initial masses defined as MO1 and MO2, see][]{nguyen22}. This corresponds to $\gmagabs\approx3.5$~mag, with some dependence on metallicity. Since this is clearly an ad hoc assumption, it appears wise to keep this heavily-populated mass interval out of the fitting range. For this reason, in most of our solutions we will use the $\gmagabs<2.0$~mag range only. This cut in brightness implies that the main sequence stars are limited to $\gcolorabs\lessapprox1$, or equivalently to $\Teff\gtrapprox5000$~K \citep{mucciarelli20} and  spectral types earlier than late-G.
    \item As discussed in \citet{fremat23}, \vbroad measurements may suffer from an insidious bias: for very hot stars, they are probably underestimated at the faint brightness limit, as revealed by the trends of \vbroad with the RVS apparent magnitude, \gmagRVS, in several \Teff bins (see their figure 15). The \gmagRVS limit at which the effect becomes troubling is of about $ \gmagRVS>10$~mag: above this brightness limit, the offsets in \vbroad seem to be limited to less than 30~\kms, for 7 of the 8 \Teff bins investigated in \citet{fremat23}. The exception is the 9500~K \Teff bin, which for unknown reasons seems to present a somewhat larger bias as a function of \gmagRVS. Fortunately, our samples are largely above this $\gmagRVS=10$ limit, especially when we adopt the $\gmagabs<2$~mag limit in the analysis. This is demonstrated by the numbers in the fourth and fifth columns of Table~\ref{tab:counts_zlice1}. Anyway, we should keep in mind that hot stars at the faint end of our sample may still be slightly affected by a systematic underestimate of \vbroad, of the order of a few $10$~\kms.
\end{enumerate}

As for the vertical slices to be used, we decide to limit to those with $|z|<400$~pc, simply because slices farther from the Galactic Plane present both (1) a low level of completeness in their \vbroad data, and (2) potentially-larger errors in \vbroad, and thus may violate the assumption that \vbroad corresponds to \vsini (Fig.~\ref{fig:vbroaderrors}). Therefore, we are left with 8 slices to be considered in this work. Properties of these slices, together with a few more which have been discarded, are listed in Table~\ref{tab:counts_zlice1}.

\subsection{The fitting method}
As in \citet{mazzi24}, to find the best-fitting model M (the set of $\theta_n$ with the lowest $-\ln\mathcal{L}(\theta)$) we start from a quite simple initial state: an even distribution of $a_i$ and $b_k$ values, and null values for the other parameters. Then, the fitting method consists of two separate phases: The first phase approaches the solution via an \textit{Adam} stochastic gradient descent algorithm \citep{adam}. The second phase consists in performing a Markov chain Monte Carlo (MCMC) algorithm, namely the No-U-Turn Sampler \citep[NUTS;][]{nuts}, which is a variation of the Hamiltonian Monte Carlo (HMC) algorithm. Both methods are well suited to our problem, which involved the optimisation of so many parameters. We use the \texttt{numpyro} Python package\footnote{\url{https://github.com/pyro-ppl/numpyro}} \citep{phan2019numpyro,bingham2019pyro}, a ``lightweight probabilistic programming library'' that takes advantage of the \texttt{jax} library\footnote{\url{https://github.com/google/jax}} \citep{jax2018github} for automatic differentiation and just-in-time compilation.

We apply our method to the data described in Sect.~\ref{sec:data} and Table~\ref{tab:counts_zlice1}.  In a typical run, we use 1000 iterations of the \textit{Adam} optimiser with a learning rate of $0.1$, and we find that increasing the number of iterations does not reduce the loss in most cases. In the subsequent MCMC phase, we make the chain walk 1250 steps, and we discard the initial 250 steps as warm-up. The final result is then taken from the distribution of parameters determined from the MCMC run. The errors on the best-fit parameters are derived from the steps of the MCMC. In particular, we take the chain after the warm-up phase and compute the $68^{\mathrm{th}}$ and $94^{\mathrm{th}}$ percentiles of the parameters as our confidence regions.

Finally, we recall that this specific method was validated by \citet{mazzi24} via a series of tests in which known models had their parameters recovered starting from different initial states. In all cases, the correct solution was recovered. The addition of more quantities (\vsini) and model parameters (the \omegai distribution) in the present fitting problem is unlikely to affect its reliability.

 \section{Results and discussion}
 \label{sec:results}

\subsection{Results for the sample with $\gmagabs<4.5$~mag}

\begin{figure}
    \centering
    \centering $0<z[\mathrm{pc}]<52.63$\\
    \includegraphics[width=\columnwidth]{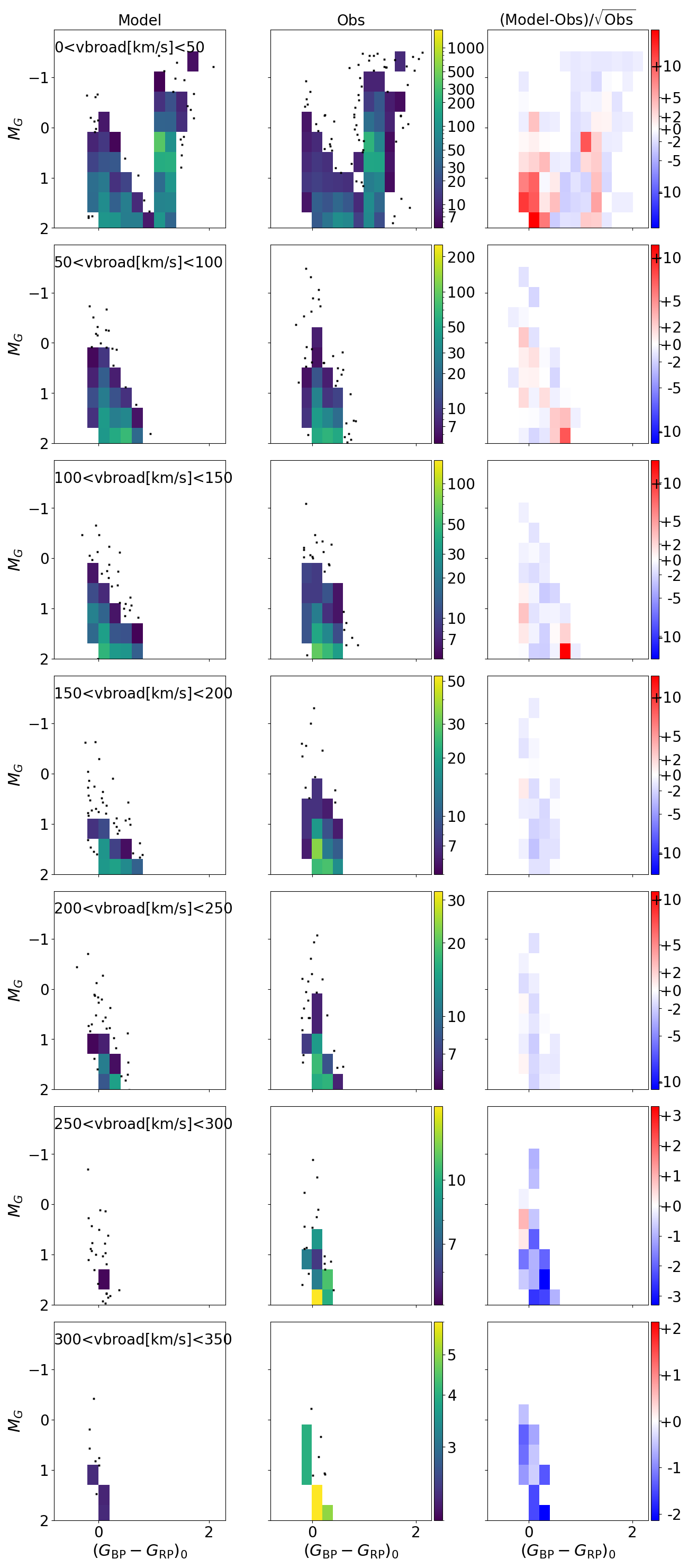}
    \caption{
    The VCAMD fitting resulting for the case using 2 vertical slices of $|z|<52.63$~pc and limited to $\gmagabs<4.5$~mag. For simplicity, just the slice with $0<z[\mathrm{pc}]<52.63$ is plotted here. From top to bottom, the panels present the results for the seven intervals of \vbroad (or, equivalently, \vsini, in \kms). From left to right, the columns illustrate the best-fitting model, $\mathrm{M}_{n,j}$, the data, $\mathrm{O}_{n,j}$, and their differences divided by the expected $1\sigma$ shot noise (estimated as $\sqrt \mathrm{O}_{n,j}$). In the first two columns, the colour scale is used for all VCAMD bins containing more than 5 stars; those with less stars are illustrated by means of a small dot for every star.}
    \label{fig:result_slice1_2slices_res4x_G4.5}
\end{figure}

Let us first discuss the results for our total sample, including all stars with $\gmagabs<4.5$~mag. For simplicity, we start with the case using 2 slices, limited to $|z|<52.63$~pc, which present the largest number of stars in their VCAMDs. The results are shown in Fig.~\ref{fig:result_slice1_2slices_res4x_G4.5}, in VCAMDs presenting the best-fitting model, the data, and their differences compared to the expected shot noise.

It is clear that the model gives a very bad representation of the data, as indicated by the large values of $(\mathrm{M}_{n,j}-\mathrm{O}_{n,j})/\sqrt{\mathrm{O}_{n,j}}$ (in the right-most panels of the figure). From a well-fitting model and for data dominated by shot noise, we would expect these residuals to be uniformly scattered at values around 0, and to be generally limited to values smaller than 3. Instead, values of up to 15 are derived even in relatively well-populated regions of the VCAMD. In the models, there is a strong excess in slow-rotating stars at the upper main sequence (top row), as well as a localized excess of moderately-fast rotating stars at $2.0\lessapprox\gmagabs\lessapprox3.5$~mag (red regions in the rightmost column, more evident from the second to the fifth \vbroad interval). These excesses are counterbalanced by a lack of model stars in other regions of the VCAMDs.

Clearly, there is a strong difficulty in the models in reproducing the \vbroad distributions around the $\gmagabs\approx2.0$~mag interval. It closely corresponds to the main sequence position of stars above which the rotation is assumed to become long-lasting in the PARSEC v2.0 models. In other words, stars with $\gmagabs>2.0$~mag are assumed to be slow-rotators by construction, due to the appearance of convective envelopes that should trigger efficient magnetic braking during the main sequence. The mass limit at which this transition occurs is only approximated in current stellar models\footnote{See \citet{goudfrooij18}, \citet{georgy19} and \citet{gossage21} for attempts to more precisely locate the transition, as well as to model magnetic braking in rotating stellar models.}. 

Therefore, our interpretation is that the PARSEC v2.0 models presented by \citet{nguyen22,nguyen25} probably underestimate the transition mass at which rotation becomes long-lasting (i.e., not quickly reduced due to magnetic braking), hence presenting an excess of fast-rotating stars in the magnitude interval immediately above $\gmagabs\approx2.0$~mag. This excess cannot be counterbalanced by our method, since a certain minimum fraction of fast-rotating stars is required to reproduce the upper parts of the main sequence. From inspection of the PARSEC v2.0 models, we estimate that the required changes in this mass limit could be as small as 0.2~\Msun. Rather than changing this mass limit \citep[which would imply recomputing a fraction of the stellar models from][] {nguyen22,nguyen25}, in the following we avoid the problem by further limiting the VCAMD region used in this work to $\gmagabs<2.0$~mag. In this way, we deal only with stellar models that fully suffer the effects (evolutionary and geometric) of their initial rotation.

\subsection{Results for the sample with $\gmagabs<2.0$~mag}

\begin{figure}
    \centering $0<z[\mathrm{pc}]<52.63$\\
    \includegraphics[width=\columnwidth]{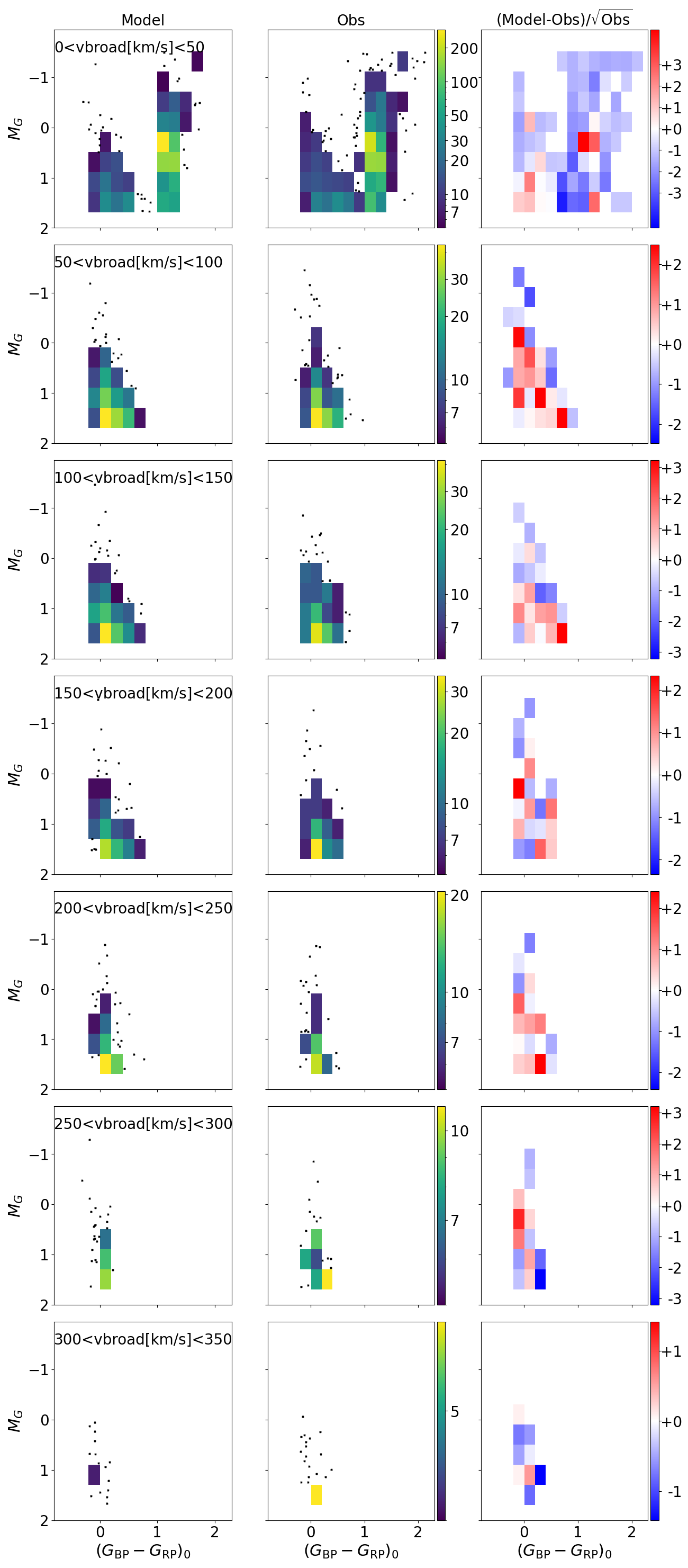}
    \caption{
    The same as in Fig.~\ref{fig:result_slice1_2slices_res4x_G4.5}, but for the case limited to $\gmagabs<2.0$~mag and using just the two slices with $|z|<52.63$~pc. Again, for simplicity just the result for the slice with $0<z[\mathrm{pc}]<52.63$ is plotted here.}
    \label{fig:result_slice1_2slices_res4x_G2.0}
\end{figure}

\begin{figure*}
    \centering
    \includegraphics[width=\textwidth]{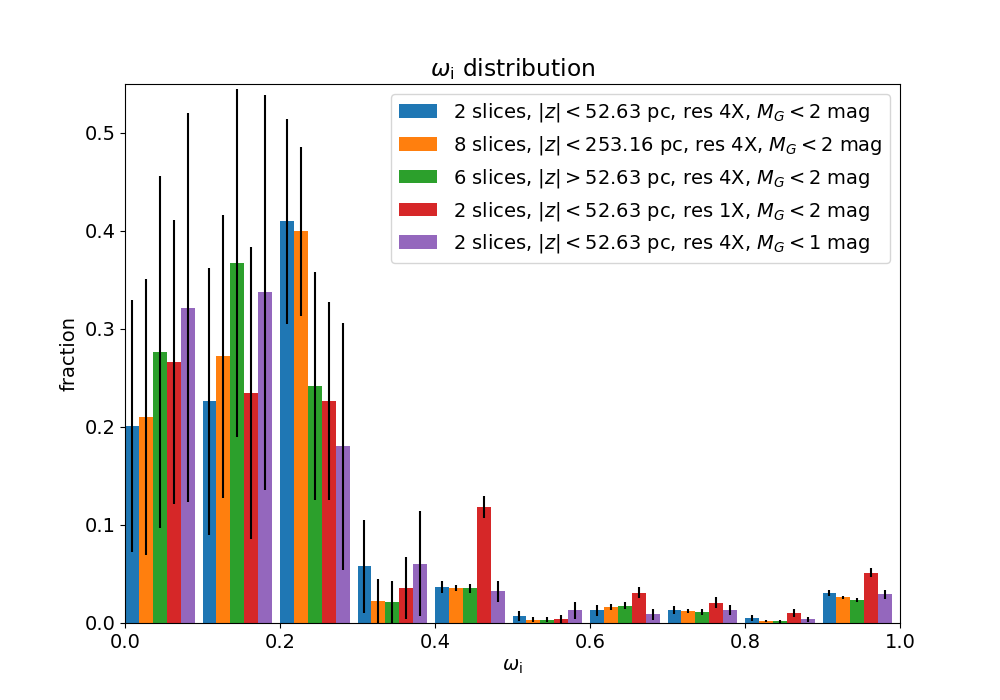}
    \caption{The distribution of initial rotational velocities derived from the several cases discussed in this work. In the horizontal axis we have the bins of \omegai, corresponding to the 10 values of the index $k$. The vertical axis instead presents the fraction of populations in each \omegai bin, corresponding to the parameters $b_k$ derived from the fitting. The shaded-areas represent the median solutions, whose sum over all \omegai bins is equal to 1.0. Error bars show the 68\% confidence intervals.}
    \label{fig:omegaidist}
\end{figure*}

Let us now discuss the results for the sample limited to $\gmagabs<2.0$~mag. The results are illustrated in Fig.~\ref{fig:result_slice1_2slices_res4x_G2.0}, for the case using the two slices closest to the Galactic Plane. Just the slice $0<z[\mathrm{pc}]<52.63$ is shown in the figure, but similar-quality results are available for the other slice ($-52.63<z[\mathrm{pc}]<0$). Now the residuals are well-distributed across the VCAMD, assuming maximum values of just 4 times those expected from shot noise (indicated, approximately, in the rightmost column in the plot). The comparison with the previous case of Fig.~\ref{fig:result_slice1_2slices_res4x_G4.5} indicates that the problem of the transition mass has been largely avoided with the cut at $\gmagabs<2.0$~mag.

Figure~\ref{fig:omegaidist} shows the corresponding distribution of initial rotational velocities, together with its 68\% confidence intervals. It is evident that the solution requires a large fraction of initial slow-rotators. The three initial velocity bins, with $\omegai<0.3$ and $\sum_{k=1,2,3} b_k\approx0.84$, enclose this large fraction. The relatively large error bars found at these low-velocity bins are probably indicative of the very similar PMs at the limit of small rotational velocities -- at which models have negligible evolutionary effects due to rotation, and gravity darkening is largely absent even during the main sequence. Given that similarity, the exact \omegai bin in which the slow-rotators are placed during the MCMC steps, actually makes little difference. On the other hand, Fig.~\ref{fig:omegaidist} shows that models with larger rotation rates are required with $b_k$ fractions that vary between 0 and 0.058, and their values are determined with good confidence: For the $k>4$ bins with non-negligible values, the relative error bars $\sigma(b_k)/b_k$ are typically smaller than 40~\%. This leads us to conclude that \textit{to explain the \vbroad distribution, just $\approx5.5$~\% of the stars are required to be born as fast rotators, with $\omegai>0.6$}.

\begin{figure*}
    \begin{minipage}{\columnwidth}
    \centering $0<z[\mathrm{pc}]<52.63$\\
    \includegraphics[width=\columnwidth]{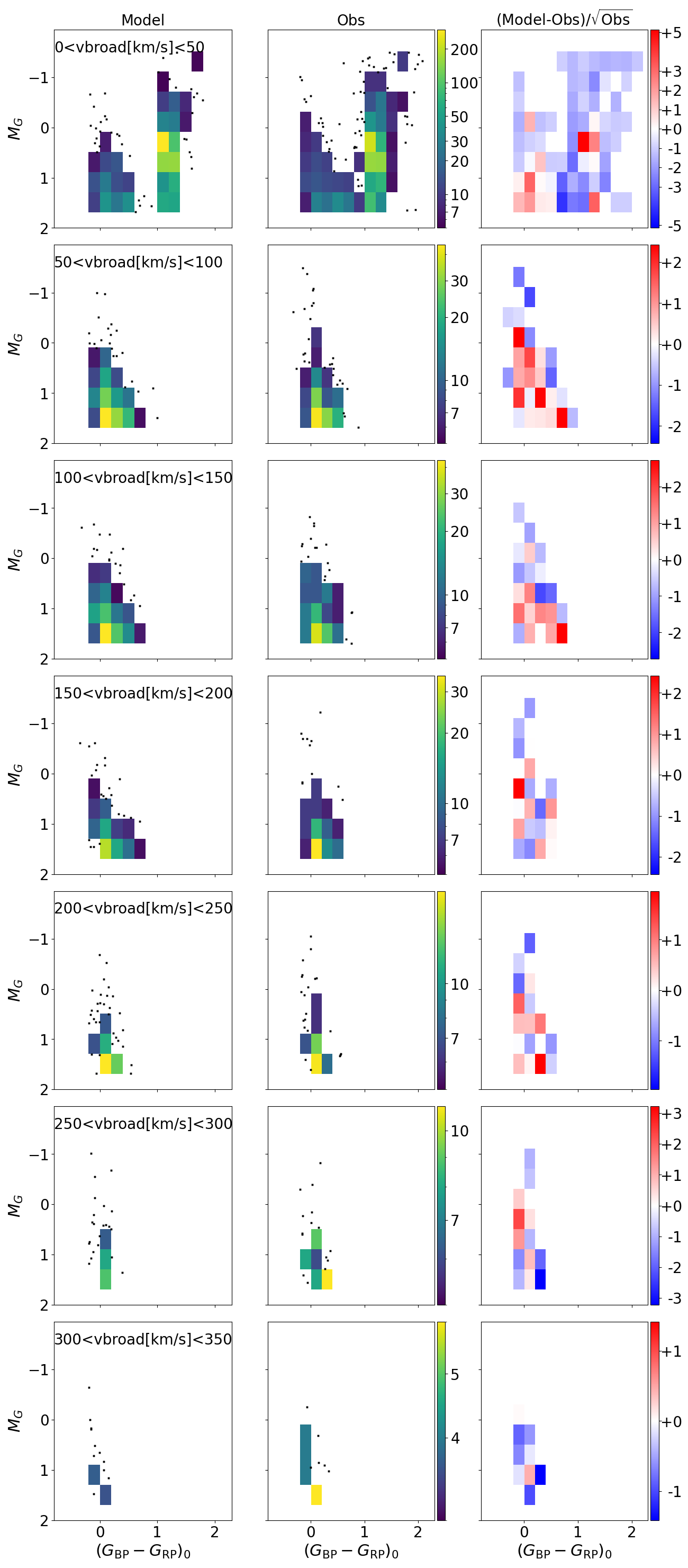}
    \end{minipage}
    \begin{minipage}{\columnwidth}
    \centering $157.89<z[\mathrm{pc}]<263.16$\\
    \includegraphics[width=\columnwidth]{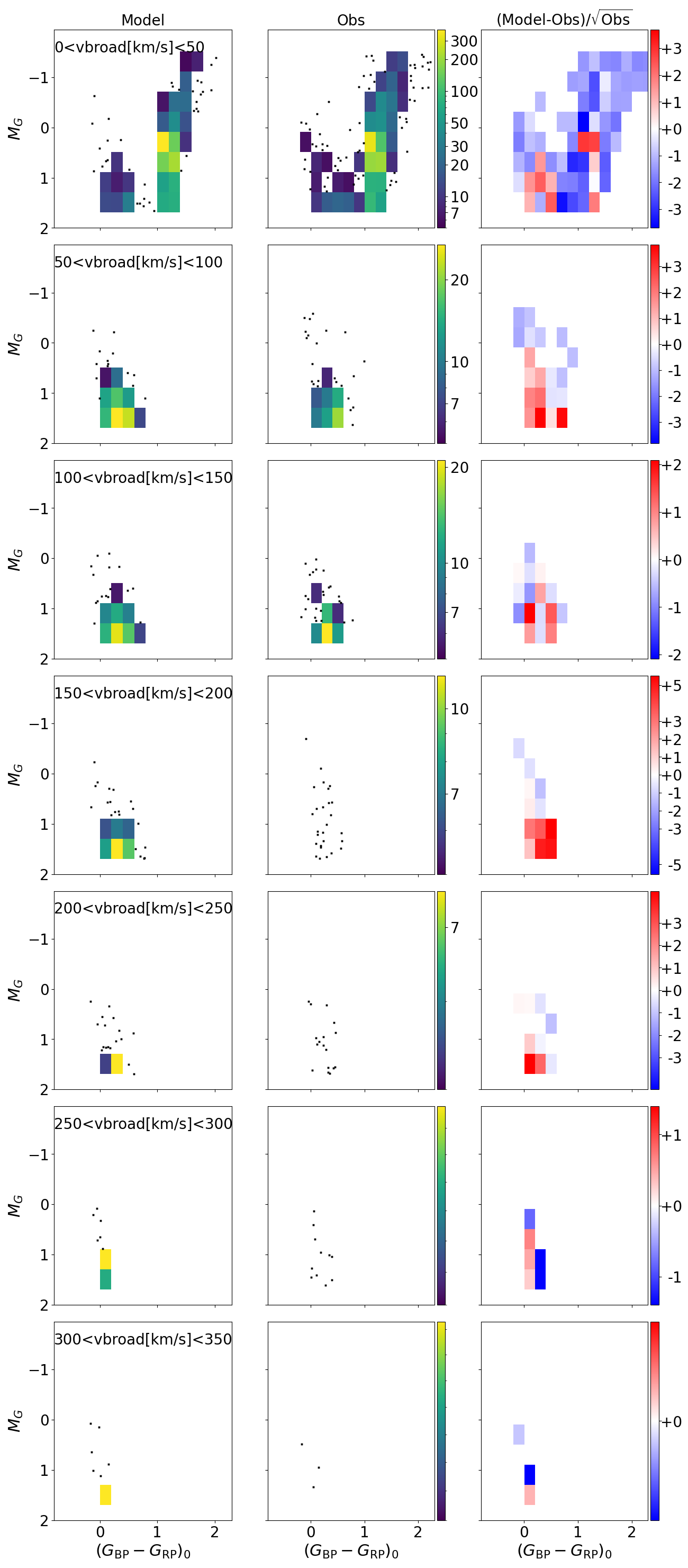}
    \end{minipage}
    \caption{The same as in Fig.~\ref{fig:result_slice1_2slices_res4x_G2.0}, but for the case using 8 vertical slices, limited to $\gmagabs<2.0$~mag, and showing both the results at low $|z|$ (left panels) and at high $|z|$ (right panels). 
    }
    \label{fig:result_slice1_8slices_res4x_G2.0}
\end{figure*}

Figures~\ref{fig:result_slice1_8slices_res4x_G2.0} and \ref{fig:omegaidist} show the results when we include 8 slices, therefore sampling the entire interval with $|z|<263.16$~pc. Again, it turns out that the VCAMDs are overall well reproduced (also when we inspect all the other vertical slices not shown in the figure), and the derived distribution of \omegai is very similar to the 2-slices case previously shown. 

Could the stability of these results be a simple consequence of being driven by the two well-populated $|z|<52.63$~pc slices, which are the most affected by extinction and its correction? To test this possibility, Fig.~\ref{fig:omegaidist} also shows the results of excluding these two slices from the sample. Again, the distribution of \omegai turns out to be essentially the same as before. 

Table~\ref{tab:b_k} summarizes the $b_k$ values obtained from a few different cases. All of them, together with the $b_k$ histograms of Fig.~\ref{fig:omegaidist}, confirm the trends above.

\begin{table*}
    \caption{$b_k$ values of the solutions discussed in this work.
    }
    \label{tab:b_k}
     \begin{tabular}{@{\extracolsep{4pt}}cccccccc@{}}
       \hline 
             & & \multicolumn{5}{c}{$b_k$ for} \\   
            \cline{3-8}
            & & 2-slices& 2-slices & 8-slices & 6-slices & 2-slices & 2-slices \\
            & & $|z|<52.63$~pc & $|z|<52.63$~pc & $|z|<263.16$~pc & $52.63\!<\!|z|\!<\!263.16$ & $|z|<52.63$~pc &$|z|<52.63$~pc \\
            & & $\gmagabs<4.5$& $\gmagabs<2.0$ & $\gmagabs<2.0$ & $\gmagabs<2.0$ & $\gmagabs<2.0$ & $\gmagabs<1.0$ \\
        $k$ & $\omegai$ & resolution 4X & resolution 4X & resolution 4X & resolution 4X & resolution 1X & resolution 4X\\
       \hline 
         1 & 0--0.1 & $0.4223\pm0.2094$ & $0.2009\pm0.1282$ & $0.2101\pm0.1410$ & $0.2767\pm0.1798$ & $0.2667\pm0.1450$ & $0.3216\pm0.1986$ \\
         2 & 0.1--0.2 & $0.4455\pm0.2115$ & $0.2263\pm0.1362$ & $0.2720\pm0.1447$ & $0.3669\pm0.1775$ & $0.2347\pm0.1491$ & $0.3373\pm0.2015$ \\
         3 & 0.2--0.3 & $0.0805\pm0.0268$ & $0.4098\pm0.1044$ & $0.3995\pm0.0863$ & $0.2422\pm0.1162$ & $0.2270\pm0.1010$ & $0.1801\pm0.1263$ \\
         4 & 0.3--0.4 & $0.0089\pm0.0077$ & $0.0579\pm0.0476$ & $0.0223\pm0.0224$ & $0.0211\pm0.0217$ & $0.0358\pm0.0319$ & $0.0606\pm0.0537$ \\
         5 & 0.4--0.5 & $0.0246\pm0.0011$ & $0.0369\pm0.0063$ & $0.0359\pm0.0033$ & $0.0353\pm0.0043$ & $0.1184\pm0.0113$ & $0.0323\pm0.0111$ \\
         6 & 0.5--0.6 & $0.0004\pm0.0003$ & $0.0070\pm0.0054$ & $0.0036\pm0.0026$ & $0.0034\pm0.0027$ & $0.0042\pm0.0040$ & $0.0129\pm0.0089$ \\
         7 & 0.6--0.7 & $0.0062\pm0.0008$ & $0.0128\pm0.0054$ & $0.0162\pm0.0030$ & $0.0176\pm0.0038$ & $0.0307\pm0.0057$ & $0.0088\pm0.0059$ \\
         8 & 0.7--0.8 & $0.0029\pm0.0009$ & $0.0129\pm0.0040$ & $0.0122\pm0.0023$ & $0.0115\pm0.0029$ & $0.0208\pm0.0055$ & $0.0135\pm0.0051$ \\
         9 & 0.8--0.9 & $0.0022\pm0.0007$ & $0.0050\pm0.0028$ & $0.0022\pm0.0014$ & $0.0017\pm0.0014$ & $0.0106\pm0.0041$ & $0.0036\pm0.0029$ \\
         10 & 0.9--0.99 & $0.0063\pm0.0004$ & $0.0305\pm0.0030$ & $0.0262\pm0.0016$ & $0.0237\pm0.0018$ & $0.0512\pm0.0047$ & $0.0293\pm0.0046$ \\
       \hline
         1--3  & 0--0.3 & $0.9483\pm0.2988$ & $0.8370\pm0.2142$ & $0.8817\pm0.2197$ & $0.8858\pm0.2781$ & $0.7284\pm0.2312$ & $0.8390\pm0.3098$ \\
         7--10 & 0.6--0.99 & $0.0177\pm0.0015$ & $0.0612\pm0.0079$ & $0.0567\pm0.0044$ & $0.0545\pm0.0053$ & $0.1133\pm0.0101$ & $0.0553\pm0.0094$ \\
         8--10 & 0.7--0.99 & $0.0115\pm0.0012$ & $0.0484\pm0.0058$ & $0.0405\pm0.0031$ & $0.0369\pm0.0037$ & $0.0826\pm0.0083$ & $0.0465\pm0.0074$ \\
       \hline 
    \end{tabular}
\end{table*}

\subsection{The SFH and its trends with $|z|$}

An outstanding result from \citet{mazzi24} is that the SFH varies systematically with the vertical scale $|z|$, with slices farther from the Plane showing increasingly larger fractions of older stellar populations. Alternatively, the data was interpreted as showing the clear signature of the gradual increase of scale height of stellar populations with their age. The same trends can be verified with the present models, with the difference that we will be considering stellar ages affected by rotation.

\begin{figure*}
    \begin{minipage}[t]{0.33\textwidth}
    \centering $-263.16<z[\mathrm{pc}]<-157.89$\\
    \includegraphics[width=\textwidth]{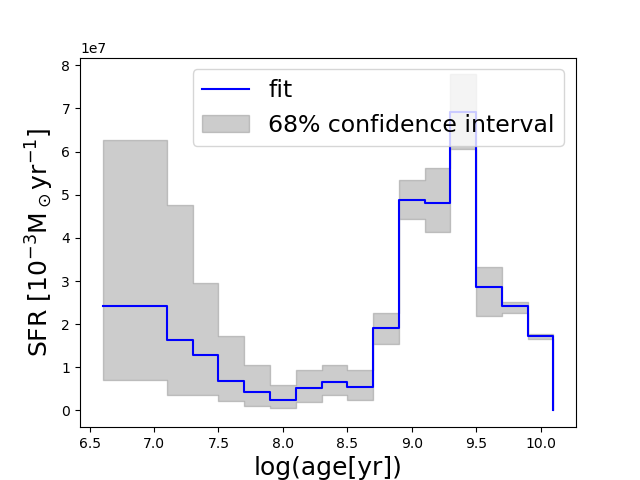}
    \end{minipage}
    \begin{minipage}[t]{0.33\textwidth}
    \centering $-157.89<z[\mathrm{pc}]<-105.26$\\
    \includegraphics[width=\textwidth]{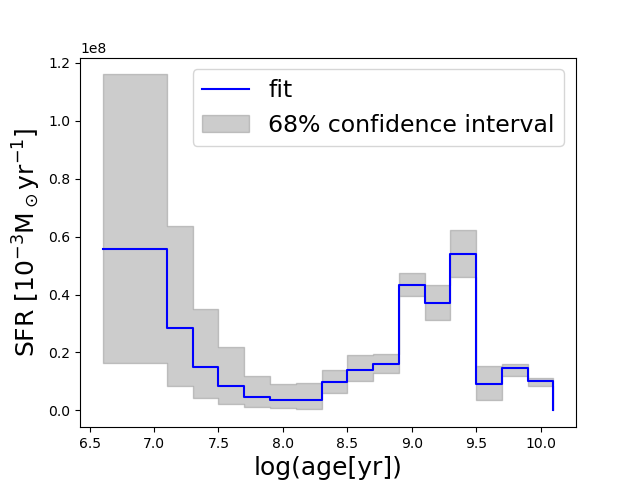}
    \end{minipage}
    \begin{minipage}[t]{0.33\textwidth}
    \centering $-105.26<z[\mathrm{pc}]<-52.63$\\
    \includegraphics[width=\textwidth]{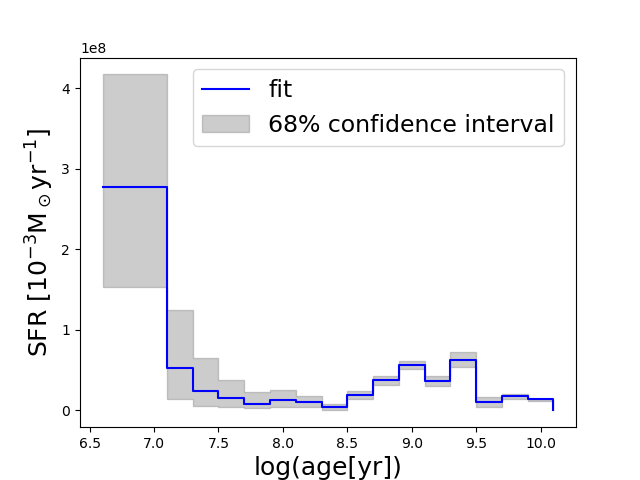}
    \end{minipage}
    \\\vspace{0.8cm}
    \begin{minipage}[t]{0.33\textwidth}
    \centering $-52.63<z[\mathrm{pc}]<0.0$\\
    \includegraphics[width=\textwidth]{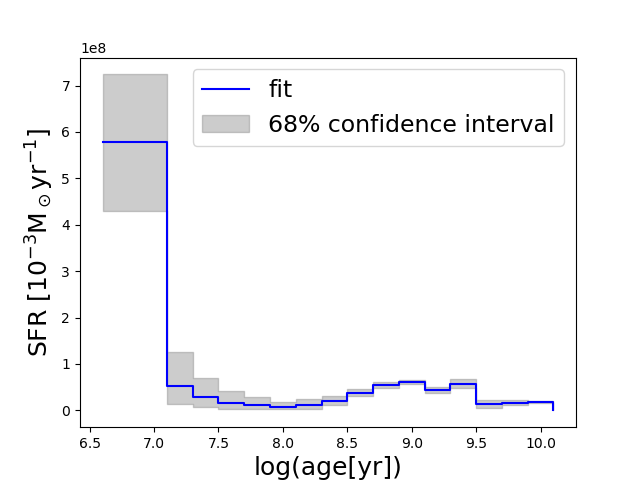}
    \end{minipage}
    \begin{minipage}[t]{0.33\textwidth}
    \centering $0.0<z[\mathrm{pc}]<52.63$\\
    \includegraphics[width=\textwidth]{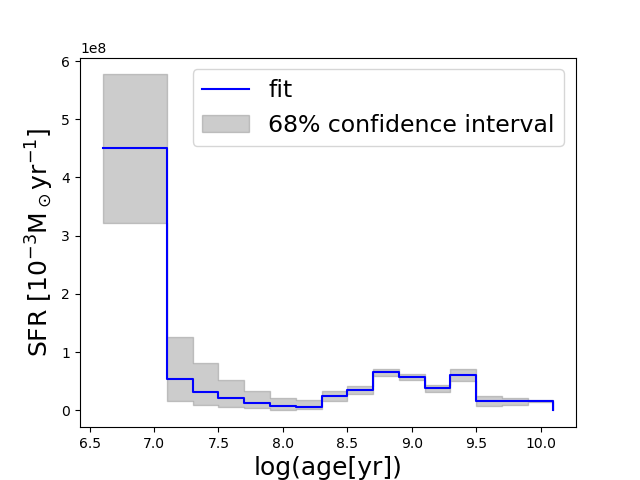}
    \end{minipage}
    \begin{minipage}[t]{0.33\textwidth}
    \centering $52.63<z[\mathrm{pc}]<105.26$\\
    \includegraphics[width=\textwidth]{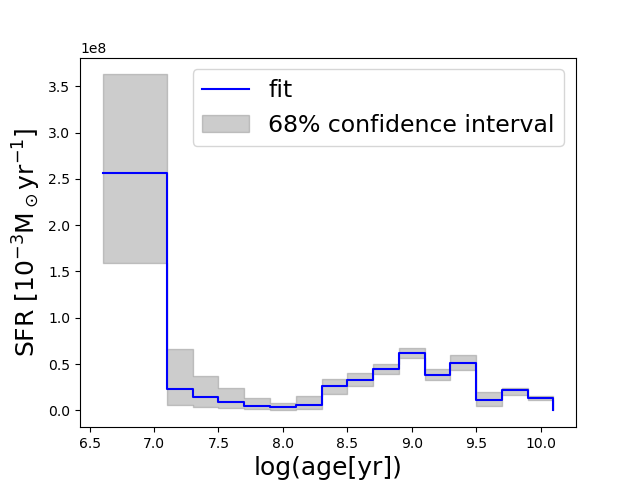}
    \end{minipage}
    \\\vspace{0.8cm}
    \begin{minipage}[t]{0.33\textwidth}
    \centering $105.26<z[\mathrm{pc}]<157.89$\\
    \includegraphics[width=\textwidth]{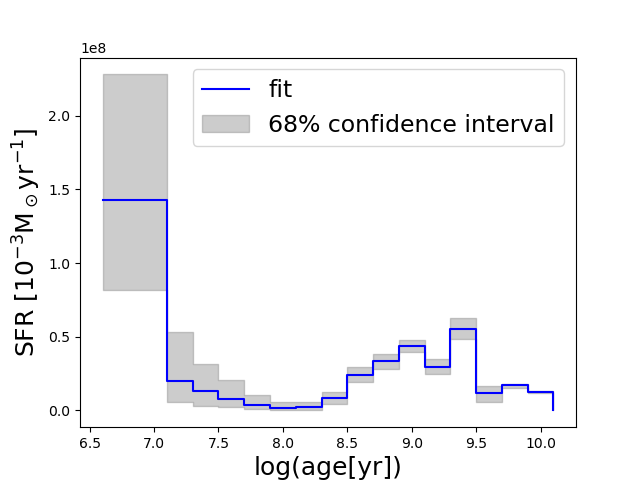}
    \end{minipage}
    \begin{minipage}[t]{0.33\textwidth}
    \centering $157.89<z[\mathrm{pc}]<263.16$\\
    \includegraphics[width=\textwidth]{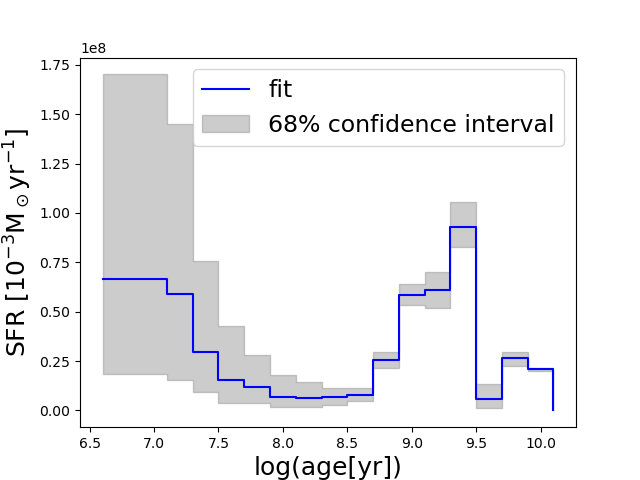}
    \end{minipage}
    \caption{The derived star formation rate as a function of age, for the 8 slices of the case $\gmagabs<2.0$~mag (see Fig.~\ref{fig:result_slice1_8slices_res4x_G2.0}). 
    }
    \label{fig:verticalSFHs}
\end{figure*}

Figure \ref{fig:verticalSFHs} shows the star formation rate as a function of age, SFR$(t)$, derived for all 8 slices in the $\gmagabs<2.0$ case. It is well evident that the slices with low $|z|$ concentrate the young star formation, and that slices with high $|z|$ are dominated by the intermediate-to-old populations.
We refrain to derive from this plot the same kind of constraints on the scale heights of different populations, as was done in \citet{mazzi24}. This because the range in heights (namely $|z|<263.16$~pc) is now very limited compared to the study of \citet{mazzi24}, who extended the SFH determinations up to heights of 1300~pc.

Surprisingly, all vertical slices present a peak of star formation at the youngest age bin, $6.6<\logtyr<7.1$. As suggestive as this peak can be, it actually represents a very minor fraction of the total age interval (namely 0.07~\%) and of the total number of fitted stars. For the oldest ages, $9.5<\logtyr<10.1$, the SFR$(t)$ appears significantly reduced in comparison with those derived by \citet{mazzi24} using non-rotating models. It is hard to interpret this result, since also the CAMD regions being analysed changed significantly in the present work.

\section{conclusions}
\label{sec:conclusions}

\subsection{Summary of main results}

This work is based on the assumption that the \gaia RVS \vbroad data contain crucial information on the distribution of initial rotational velocities of field stars. We have shown how this information can be retrieved with the aid of PARSEC v2.0 models including the main effects of rotation. In doing so, we conclude that:
\begin{itemize}
    \item The field stars contain a large fraction of initial slow rotators, with $\approx80$~\% having initial rotation rates $\omegai<0.3$. 
     \item The observed fractions of stars with large \vbroad requires just a modest, but well-constrained, fraction of very fast rotators; namely, just between 5 and 10~\% of stars are found to be born with $\omegai>0.6$. 
    \item Present stellar evolution models from PARSEC v2.0 appear to be suitable to this problem, when we avoid the low-luminosity region ($\gmagabs\gtrapprox2$~mag) that includes the transition between models with and without efficient magnetic braking.
\end{itemize}
The numerical reliability of these conclusions, however, depends on a few crucial assumptions, or limitations, that we detail in the forthcoming Sect.~\ref{sec:limitations}. 

\subsection{Discussion of main results}

Some of our conclusions are surprising, in the context of previous measurements of rotation:

\paragraph*{Comparison with \citet{royer07}:} 
These authors derived the distribution of rotational velocities in the Milky Way field, starting from the most extensive and homogeneous spectroscopic measurements of \vsini available at the time \citep[based on][]{abt95,abt02,slettebak75}, for a few thousands of bright stars. The distributions of $\omega$ were derived for subsamples of different spectral types (B9, A0-A1, A2-A3, A4-A6, A7-A9, and F0-F2; see their figure 10), after excluding the known binaries. Some very reasonable assumptions were involved, for instance, the distribution of spin axes was assumed to be isotropic, as in the present work. 

Surprisingly, their final distributions of $\omega$ are, in all cases, heavily weighted towards high $\omega$ values: for all spectral subgroups, more than half of the stars rotate with $\omega>0.6$, and there is a marked scarcity of stars of $\omega\lessapprox0.3$. 

Stars generally slow-down their equatorial tangential velocities when evolving along the main sequence (see figure 5 in \citealt{nguyen22}), although their $\omega$ values actually increase (see figure 12 in the same paper). However, the increase in $\omega$ is very modest for stars which started their lives as slow rotators, with $\omegai\lessapprox0.3$. Therefore, if the results by \citet{royer07} were converted from $\omega$ to \omegai distributions, the derived fractions of fast rotators would change very little, with the distributions still being strongly dominated by the fast rotators. \textit{We conclude that the \citet{royer07} measurements are in striking contrast with our \omegai determinations, which suggest far smaller fractions of fast rotators among field stars} (see Table~\ref{tab:b_k}). At present, we do not know the origin of this discrepancy, but suspect it might be in the very different samples involved in these works: the \gaia sample build by us comprises more and fainter stars than the \citet{royer07} sample, and includes a much wider range of spectral types. That said, more work is needed to clarify the real differences between the two datasets.

\paragraph*{Comparison with Magellanic Cloud clusters:}
The importance of rotation in shaping the CAMDs of young clusters in the Magellanic Clouds has long been recognized, since the first suggestions by \citet{bastian09} until the more compelling data and detailed simulations contained in, for example, \citet{niederhofer15}, \citet{milone18}, \citet{gossage19}, \citet{lipatov22}, \citet{ettorre24}, \citet{bastian25}, and \citet{kamann25}. The most striking observations regard clusters younger than $\approx300$ Myr, like NGC~1818, NGC~1850, NGC~1856 and NGC~1866 \citep{marino18,milone17,kamann25}, which contain double main sequences (not due to binaries), indicative of the presence of both slow and fast rotators. Efforts to quantify the fractions of fast rotators are indeed frequent in the above-mentioned literature; for instance, the works by \citet{bastian17} and \citet{ettorre24} estimate fractions between 30 and 80~\% for some of these clusters. We recall that \citet{ettorre24}'s analysis uses essentially the same evolutionary models, and a similar technique to derive the best-fitting models, as the present work.

Again, it is not easy to relate these results to our present measurements for the Solar vicinity, but it is clear that the most populous young MC star clusters are in stark contrast with the \omegai distributions found in this work.

\paragraph*{Comparison with Galactic open clusters:}
Following the early studies by \citet{brandt15} on the classical Galactic open clusters (OC) Praesepe and Hyades, \citet{cordoni18} showed that extended main sequence turn-offs and split main sequences were a common feature in all young OCs, and the signature of the presence of both slow and fast rotators. The indication was only reinforced by the subsequent works including projected rotational velocities, such as \citet{cordoni24}, \citet{wen25} and \citet{pancino26}. \citet{rao26} searched for the signatures of fast rotators in a sample of 53 OCs and clearly detected them in 15, with fast rotators populating the red part of the main-sequence turn-off. For these clusters, they detect a median fraction of slow rotators of 0.41. Although this fraction cannot be generalised to the entire sample of OCs (where measurements of main sequence broadening may be hampered by the presence of differential extinction), it already indicates that fast rotators are more common in OCs than the $\approx5$ to 10~\% fraction that we estimate for the field stars in the present work.

\paragraph*{Consequences of these trends:}
If we were to judge from the trends indicated above, a possible conclusion is that the fraction of stars born as fast rotators may strongly vary among stellar populations, going from the modest fractions found in the Solar Vicinity field (this paper), to the ``common feature'' identified in Galactic OCs, to the prevalence seen in the most massive young clusters of the Magellanic Clouds. This trend is to be further tested and possibly understood in terms of the conditions met at the period of star formation in these different environments. But if the trend is to be confirmed, some consequences are clear:
\begin{itemize}
    \item It suggests a picture in which \textit{star formation in giant molecular clouds occurs in two distinct modes}: stars in clusters are born with high rotational velocities being impressed at their birth, while field stars are not. Such dual channels to form stars have already been suggested in the past, without invoking a difference in rotational properties. For instance \citet{mckee07} and \citet{kennicutt12} refer to a picture in which star clusters are born in clumps, and field stars are formed in cores inside molecular clouds. Alternatively, one may think of a scenario in which, being most of the stars formed in star clusters, those lost to form the field correspond to those less gravitationally bounded \textit{and} with less initial angular momentum.
    \item Since young star clusters contain fractions of fast-rotating stars far larger than the Galactic field, \textit{the stellar models used to characterize star clusters should not be applied to field stars, and vice-versa}. 
\end{itemize}
This latter point has been one of the most pressing to us. Open clusters have been used systematically to test stellar evolution models since their beginning. Magellanic Cloud clusters have been particularly appreciated in this field due to their large numbers of stars in evolved phases, which have permitted the discussion of parameters such as the efficiency of convective core overshooting \citep{rosenfield17}, the core masses and luminosities at the core-Helium burning stage and including their Cepheid variables \citep{costa19b}, the integrated light and lifetimes of the thermally-pulsing asymptotic giant branch phase \citep{girardi13}, the mass limits for the formation of carbon stars \citep{frogel90, marigo96}, etc. The same has been true, to a smaller extent, for Galactic OCs, with some particular applications being the study of the initial-final mass of white dwarfs \citep{marigo20, prisegen23}, the onset of efficient convective cores \citep{reyes24}, and the formation of blue stragglers \citep{linck26}. Moreover, they have been fundamental calibrators in the gyrochronology age-dating method of field stars \citep{barnes03,meibom15,godoy21}. Discovering that cluster stars \textit{may not be representative of the stars found in the galactic fields} may have far-reaching consequences. At the very least, \textit{it should prompt a systematic recalibration of stellar evolutionary parameters, possibly with different samples being used for both fast- and slow-rotators}.

\subsection{Limitations}
\label{sec:limitations}

Given the far-reaching consequences of a fraction of fast rotators that depends on the environment, we should also keep in mind that these conclusions are preliminary. Indeed, the varying indications about the distributions of \omegai in clusters and field stars come from very different data and methods, and cannot be put on the same ground that easily. Moreover, the present work adopts a few simplifications that still have to be faced, such as:
\begin{itemize}
\item We assume that \vsini is well represented by \gaia's \vbroad parameter, as extensively discussed in \citet{cordoni24}. Moreover, we assume that the measured \vbroad determined using plan-parallel spectral models (hence corresponding to spherical stars with a uniform surface) in \citet{fremat23} is equivalent to the \vtaneq determined in our (non-spherical, non-uniform surface) PARSEC v2.0 rotating models. This latter assumption is risky for the most rapidly-rotating stars, which should present large deviations from spherical symmetry, and large pole-to-equator variations in surface temperature and hence in surface brightness \citep[e.g.,][]{girardi19}. Despite the evident inconsistencies, the association of \vbroad with the \vsini of spherical stars is becoming a praxis in the current literature \citep[see also][]{cordoni24,rao26,pancino26}: This is not only a convenient practical choice, it is sort of unavoidable since spherical symmetry is assumed at the stage of measuring the \vbroad from RVS spectra in \citet{fremat23}. Getting rid of this assumption probably implies a complete reassessment of the \vbroad measurements from \gaia, which is far beyond the capacity of the present authors. Appendix~\ref{app:vtan} however estimates that the consequences of this approximation should not be dramatic.
\item We assume that \omegai is independent of the initial mass, at least in the $\gmagabs<2$~mag interval dealt in this work. This is a convenient assumption, justified by the fact that the effects of rotation in stellar models are primarily a function of \omegai \citep[see, e.g.,][]{maeder00, costa19a}; however, a more physically-based prescription (still not available, as far as we know) would be preferable.
\item We assume that stars follow the same IMF independently of their initial rotation rate. This is another convenient assumption, but probably risky for fastest-rotating stars. Indeed, \omegai values close to 1 imply that the stars probably lost already some of their original masses while contracting towards the main sequence, due to the strong centrifugal forces. It is hard to imagine that such a process would have left their IMF unchanged.
\item We ignore the presence of close binaries, with their likely peculiar distributions of \vbroad; as well we ignore that a small fraction of the wide binaries are actually seen as single stars by \gaia.
\item We ignore the bias in the \vbroad values illustrated in figure 14 of \citet{fremat23}. They seem to imply a systematic underestimation of the rotational velocities for hot and faint stars. Fortunately, the cut at $\gmagabs<2$~mag that characterises most of our analyses, implies that we are using $\gmagRVS<10$~mag, and hence that this bias has a limited impact in our results: namely, the \vbroad offsets are likely limited to $\lesssim30$~\kms. These cannot significantly move the final distributions of \omegai derived with our method, especially regarding the total fraction of fast-rotating stars. To these likely bias, we should add the many uncertainties evinced by the comparisons between \vbroad and the \vsini values derived independently by large spectroscopic surveys \citep[see, e.g.,][]{fremat23, cordoni24}.
\item We assume that the completeness of the \vbroad data is independent of the \vbroad values themselves. This is not actually true: measured values smaller than 5~\kms are actually left out from \gaia DR3. Such values represent approximately 30 per cent of the otherwise-valid RVS data \citep[see table~1 in][]{fremat23}. Although we have no definitive information of which stars were left out of the \vbroad catalog due to this specific 5~\kms threshold, the indications we have is that they mostly correspond to faint stars: indeed, the fraction of stars with RVS data and a number of unblended transits larger than 6, and without a \vbroad value, sharply falls from 55\% at $11<\gmagRVS<12$, down to 23\% at $10<\gmagRVS<11$, further decreasing down to values of $\sim16\%$ for $\gmagRVS\approx7$. If the eliminated \vbroad data really correspond mainly of faint stars, as these numbers suggest, we are probably safe in our conclusions -- just as we are by the fact that our analyzed data have all $\gmagRVS<10$~mag (see item above).
\end{itemize}
These assumptions are presently unavoidable either because of the high computational burden necessary to abandon them, or because of features in the \gaia DR3 pipeline that probably will not be clarified before \gaia DR4. But, at least, these assumptions make possible the fitting of the line broadening in \gaia RVS data, clearly showing their high potential in providing constraints to models of populations of rotating stars. 

That said, the way forward is clearly set: we need to get rid of the above-mentioned assumptions and limitations, one by one, in order to review and hopefully consolidate the conclusions from the present work. We look forward to doing this in a subsequent work.

\section*{Data Availability}
The data underlying this article were accessed from the ESA \gaia archive (\url{https://gea.esac.esa.int/archive/}). The partial models and the best-fitting models generated in this research will be shared on reasonable request to the corresponding author.

\section*{Acknowledgements}
We acknowledge partial funding by an INAF Theory Grant 2022,
and by an INAF Large Grant 2024. GC acknowledges partial ﬁnancial support from European Union–Next Generation EU, Mission 4, Component 2, CUP: C93C24004920006, project ‘FIRES’. Y.C. acknowledges the National Natural Science Foundation of China (NSFC) No. 12573030 and 12003001, and the Natural Science Research Project of Anhui Educational Committee No.~2024AH050049. We thank the anonymous referees for the careful reading and the useful suggestions.

\bibliographystyle{mnras}
\bibliography{gaia_cmd}

\clearpage
\appendix

\section{Sensitivity to the CAMD resolution}
\label{app:CAMDresolution}

\begin{figure}
    \centering $0<z[\mathrm{pc}]<52.63$\\
    \includegraphics[width=\columnwidth]{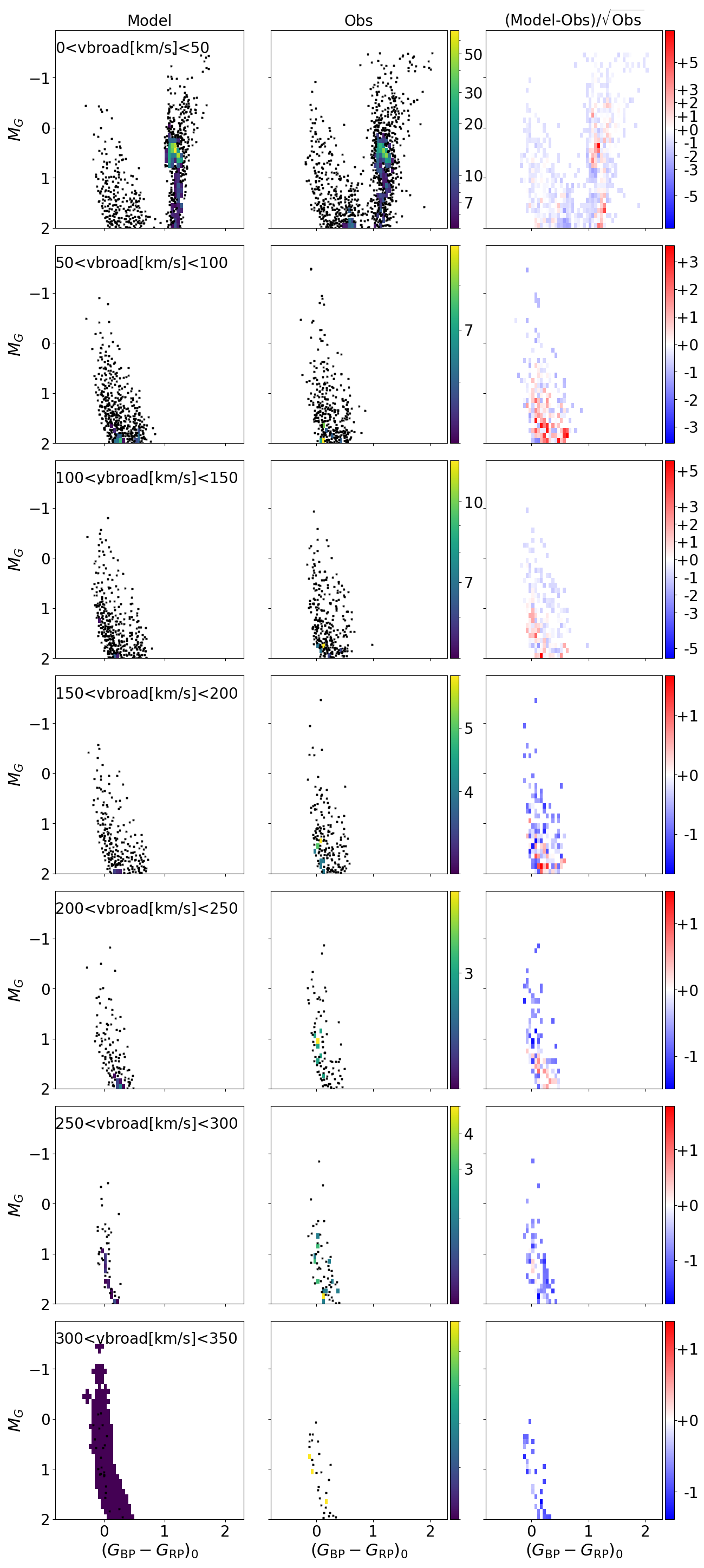}
    \caption{The same as in Fig.~\ref{fig:result_slice1_2slices_res4x_G2.0}, but for the case with high resolution in the CAMD. 
    }
    \label{fig:result_slice1_2slices_res1x_G2.0}
\end{figure}

As discussed in Sect.~\ref{sec:pmsin}, the CAMD resolution adopted to compute the PMs is inherited from the work by \citet{mazzi24}, and is subsequently degraded by a factor of 4 in both colour and magnitude (hence joining 16 colour-magnitude bins together) so that the final bins become wide enough to contain ``sizeable'' numbers of stars observed in the several \vbroad intervals -- at least in the main VCAMD regions along the main sequence and red giant branch. To test if this resolution affects significantly our results, in Fig.~\ref{fig:result_slice1_2slices_res1x_G2.0} we present the VCAMD analysis obtained with our original, very fine colour-magnitude resolution, namely $\Delta\gmagabs=0.1$~mag and $\Delta\gcolorabs=0.05$~mag. It corresponds to the original resolution at which we computed all partial models, as discussed in Sect.~\ref{sec:pmsin}. It is evident that the overall distribution of stars in the VCAMD is overall well reproduced, also in this case -- despite the larger noise due to the smaller bin-to-bin statistics.

The $b_k$ distribution derived in this case is also presented in Fig.~\ref{fig:omegaidist}. The similarity with the low-resolution case presented in Fig.~\ref{fig:result_slice1_2slices_res4x_G2.0} is still evident (see also Table~\ref{tab:b_k}), indicating that the method is little sensitive to the colour-magnitude resolution.

\section{Further sensitivity to the CAMD area being used}
\label{app:limitingCAMDarea}

As discussed in Sect.\ref{sec:results}, the outcome of our method becomes clearer when we exclude the region of $\gmagabs>2.0$~mag, hence limiting the analysis to stars which do not have their initial rotation reduced by meagnetic braking. Can we further limit this CAMD area, hence deriving constraints limited to more massive stars? This can be done, of course, but becomes seriously limited by the scarcity of the \gaia RVS data for brighter, more massive stars. This is already indicated by the star counts at $\gmagabs<1.0$~mag shown in Table~\ref{tab:counts_zlice1}. Fig.~\ref{fig:omegaidist} also shows the distribution of \omegai resulting from this case, using just the two slices closest to the Galactic Plane. Although there is some indication of a larger fraction of fast rotators in this case, the properties of the \omegai distribution are essentially the same as for the $\gmagabs<2.0$~mag cases previously shown. 

\section{On the measurement of \vbroad in rotating models}
\label{app:vtan}

As discussed above, the present work presents a fundamental inconsistency: \gaia's \vbroad \citep{fremat23} is determined assuming spherical stars, while the rotating models from PARSEC v2.0 \citep{costa19a,nguyen22,nguyen25} are non-spherical in all cases for which $\omegai>0$. Can this lead us to having \vbroad values too far from the \vtaneq, or \vsini, of our rotating models? A detailed answer to this question would require the reassessment of the way \vbroad is derived from \gaia RVS spectra, with the consistent use of the broadened spectra of rotating stellar models at varying $\omega$. This is far from an easy task. However, what are the typical, or maximum, mismatches that can occur between the \vbroad, \vtaneq, or \vsini quantities, due to the use of non-rotating models in the definition of \vbroad?

\begin{table}
    \caption{Estimated corrections in the case rotating star models were used to compute \vbroad.
    }
    \label{tab:corrections}
    \setlength\tabcolsep{3.0pt}
     \begin{tabular}{@{\extracolsep{4pt}}cccccc@{}}
        & & & & fractional \\
          $\omega$ & $\theta_\mathrm{med}$ & $r_\mathrm{med}\sin\theta_\mathrm{med}$ & $r_\mathrm{med}(r_\mathrm{pol}/r_\mathrm{eq})\sin\theta_\mathrm{med}$ & 
          correction\\
       \hline 
       0.0  & 59.8 & 0.864 & 0.864 & 0 \\
       0.3  & 59.8 & 0.864 & 0.861 & $-0.003$ \\
       0.5  & 59.8 & 0.864 & 0.854 & $-0.012$ \\
       0.7  & 56.1 & 0.858 & 0.833 & $-0.036$ \\
       0.8  & 58.4 & 0.851 & 0.812 & $-0.053$ \\
       0.9  & 57.0 & 0.838 & 0.771 & $-0.060$ \\
       0.95 & 56.2 & 0.831 & 0.737 & $-0.108$ \\
       0.99 & 54.1 & 0.810 & 0.666 & $-0.229$ \\
       0.999& 53.4 & 0.803 & 0.627 & $-0.274$ \\
       \hline 
    \end{tabular}
\end{table}

To answer this question, we deal with rotating star models as defined in \citet{girardi19}, being observed equator-on ($i=90^\circ$). In this case, the projected bolometric flux coming from any colatitude angle $\theta$ (which is $0^\circ$ at the pole, and $90^\circ$ at the equator) will be proportional to $r\sin(\theta-\varepsilon)\Teff^4$, where $\varepsilon(\theta)$ is the additional angle between the perpendicular to the surface and the radial coordinate, $r(\theta)$ is the radius with respect to the polar radius, and $\Teff(\theta)$ is the local effective temperature. All these quantities are illustrated in the figure~1 of \citet{girardi19}. Computing this quantity as a function of $\theta$ allows us to estimate the contribution of every angle to the projected bolometric flux. As a reference, Table~\ref{tab:corrections} reports its median value, $\theta_\mathrm{med}$, measured between $0^\circ$ and $90^\circ$, together with its characteristic projected radius with respect to the polar radius, $r_\mathrm{med}\sin\theta_\mathrm{med}$, and with respect to the equatorial radius, $r_\mathrm{med}(r_\mathrm{pol}/r_\mathrm{eq})\sin\theta_\mathrm{med}$. 

For solid-body rotation, the projected rotational velocity scales with $r\sin\theta$. Therefore the projected radius with respect to the equatorial radius already gives a good idea of the reduction factor in the median radial velocity, with respect to the equatorial one, as a function of $\omega$. As it can be seen in the last column of Table~\ref{tab:corrections}, the reduction factor is 0.864 for a non-rotating model, becoming 0.771 ($-6$~\%) for a fast-rotating model with $\omega=0.9$, and 0.627 ($-27$~\%) for an extremely-fast rotating model with $\omega=0.999$. These are quite modest reduction factors, at least in the interval $0<\omega<0.9$. 

Of course, these estimates are just provisory. Correct estimates would involve the complete spectral modeling of rotating stars (as done by \citealt{montesinos24} for Vega) over a wide range of effective temperatures and surface gravities and across the spectral window probed by \gaia RVS, and the subsequent re-measurement of all \vbroad quantities in the \gaia catalogue.
In this case, the corrections would probably become a more complicate function of the quantities which define the properties of rotating stellar surfaces, which are $\omega$, $\Teff_0$ and $g_\mathrm{pol}$ in the formalism used by \citet{girardi19}. Moreover, they would probably involve additional dependences on the inclination angle $i$ and on the stellar radius at the equator, $R_\mathrm{eq}$, which define the maximum value of the projected rotational velocity.

\label{lastpage}
\end{document}